\documentclass{article}
\usepackage{arxiv}
\usepackage[utf8]{inputenc}
\usepackage[T1]{fontenc}
\usepackage{graphicx}
\usepackage{xcolor}
\usepackage{amsmath,amssymb}
\usepackage{booktabs}
\usepackage{array}
\usepackage{multirow}
\usepackage{algorithm}
\usepackage{algorithmicx}
\usepackage{algpseudocode}
\usepackage{url}
\usepackage[hidelinks]{hyperref}
\hypersetup{bookmarks=false}
\title{Resume optimization with large language models disrupts candidate rankings in recruitment}
\renewcommand{\shorttitle}{Resume Optimization Disrupts Candidate Rankings}

\author{
  Marzio Di Vece\thanks{Corresponding author. E-mail: marzio.divece@sns.it} \\
  Classe di Scienze\\
  Scuola Normale Superiore\\
  Pisa, Italy \\
  \And
  Fosca Giannotti \\
  Classe di Scienze\\
  Scuola Normale Superiore\\
  Pisa, Italy \\
  \And
  Dino Pedreschi \\
  Dipartimento di Informatica\\
  University of Pisa\\
  Pisa, Italy \\
  \And
  Luca Pappalardo \\
  Classe di Scienze, Scuola Normale Superiore, Pisa, Italy\\
  Institute of Information Science and Technologies (ISTI),\\
  National Research Council of Italy (CNR), Pisa, Italy \\
}
\date{}

\begin{document}

\maketitle

\begin{abstract}
{\color{black}Job applicants can now use generative AI to tailor their resumes to any posting, while employers increasingly screen applicants with automated similarity scores. If many applicants optimize for the same posting, what remains of the information that sets them apart? Earlier work has studied aggregate hiring outcomes, fairness under strategic AI use, and hallucinated content in rewritten resumes, but not how rewriting changes who ranks at the top, or how much of that change comes from content the original resume does not support. Using real resumes and job postings that predate ChatGPT, we simulate ten successive rewriting steps by three open-weight language models, under four prompting strategies, for eight occupations, with resume–job similarity as a proxy for algorithmic screening. Rewriting makes each resume look like a better match to its posting, makes competing resumes more alike, and, after a single step, replaces more than half of the five top-ranked candidates in a pool of 20. Checking every rewritten sentence against the original resume flags 37 to 74 percent as unsupported. Replacing or removing this content undoes nearly all of the apparent gain in match and the similarity among applicants, yet more than a third of the original top five are still displaced. Verifying what resumes say is therefore not enough to preserve similarity-based rankings, with implications for how algorithmic hiring is audited and governed as AI-assisted applications become widespread.}
\end{abstract}


Large Language Models (LLMs) have become general-purpose writing assistants, enabling the rapid and inexpensive production of polished, targeted text~\cite{noy2023experimental, dell2026navigating}. 
It is therefore unsurprising that job seekers increasingly turn to LLMs to tailor their resumes to specific job postings, a practice supported by evidence that automated writing assistance improves the quality of application materials \cite{awasthi2025resumegenai} and increases hiring rates~\cite{wiles2025algorithmic}. 
At the same time, employers increasingly rely on automated screening tools, including those based on LLMs, to manage applications and identify candidates whose resumes best match the requirements of a position~\cite{Fabris2025Survey,Bevara2025Resume2Vec, Wilson2024Gender}.
These systems are not without limitations: LLM-based screening tools may favor resumes generated by the same model over human-written ones~\cite{Xu2025SelfPreferencing}, while self-promotional statements strategically inserted into resumes can inflate applicants' rankings~\cite{Baxi2026Prompt}, and LLMs can both generate gender-stereotypical resumes and exhibit gender bias when screening applicants~\cite{Elass2026Automating}.

The widespread adoption of LLM-driven resume optimization raises questions about its collective consequences. 
When many candidates independently optimize their resumes toward the same job description, their applications may become increasingly similar, potentially reducing the information available to distinguish among them.
Evidence from related contexts supports this concern: LLM-generated college admission essays exhibit distinctive linguistic patterns and greater homogeneity than human-written essays~\cite{Alvero2024Large,Moon2025Homogenizing,Lee2025Poor}, while generative AI assistance can weaken the signaling value of cover letters~\cite{Cui2025Signaling}.
Together, these findings raise concerns that LLM-driven resume optimization may undermine the ability of recruiters and automated screening systems to identify meaningful differences among candidates~\cite{GaldinSilbert2025MakingTalkCheap,Cowgill2024CheapenTalk,Cohen2025Two}.

In this study, we address three important questions that are still largely unaddressed. 
First, how does iterative LLM-driven resume optimization affect the linguistic diversity of applications competing for the same position? 
In particular, while LLM assistance reduce linguistic diversity of social media posts, academic papers, news articles~\cite{Sourati2026Shrinking,Padmakumar2024Writing,Doshi2024Generative}, as well as college admission essays and cover letters \cite{Alvero2024Large,Moon2025Homogenizing,Lee2025Poor, Cui2025Signaling}, it remains unclear to what extent independently optimizing resumes toward a common job description leads to convergence among applicants, and how these effects vary across language models, prompting strategies, and successive optimization steps. 
Second, how does this process affect the relative ranking of candidates? Although previous research suggests that aggregate interview and hiring rates remain stable overall~\cite{Cui2025Signaling,GaldinSilbert2025MakingTalkCheap}, aggregate outcomes cannot reveal whether the same candidates remain at the top of the ranking for a given position. 
Understanding these changes requires comparing candidate rankings within individual applicant pools before and after optimization.
Third, to what extent are these effects driven by the introduction of unsupported content rather than the rephrasing of genuine content? LLMs may improve alignment with a job description by emphasizing information already present in a resume, but they may also introduce skills, experiences, or accomplishments that are not supported by the original document. While recent studies have proposed methods to reduce hallucinations in LLM-assisted resume optimization~\cite{Cohen2025Two,Indukuri2026Grounded}, the contribution of unsupported content to linguistic convergence and ranking disruption remains poorly understood. 

We address these questions by systematically investigating LLM-driven resume optimization using authentic resumes and job postings from publicly available datasets collected before ChatGPT's release.
We simulate ten consecutive rounds of LLM-driven resume optimization across eight occupational categories, using a fixed language model and prompting strategy in each simulation. 
We repeat the experiments across three open-weight LLMs and four prompting strategies to assess how these choices influence the outcomes.
For each applicant pool, we track changes in lexical diversity, alignment with the target job description, similarity to the original resume, convergence among competing applications, and the relative ranking of candidates based on resume--job similarity. 
To assess the contribution of unsupported content to the observed effects, we identify claims not grounded in the original resume and correct them by restoring relevant information from the source document or removing them when no suitable replacement exists.
By comparing the outcomes before and after correction, we investigate how much of the observed changes persists when unsupported content is removed.

\begin{figure*}[t]
\centering
\includegraphics[width=\linewidth]{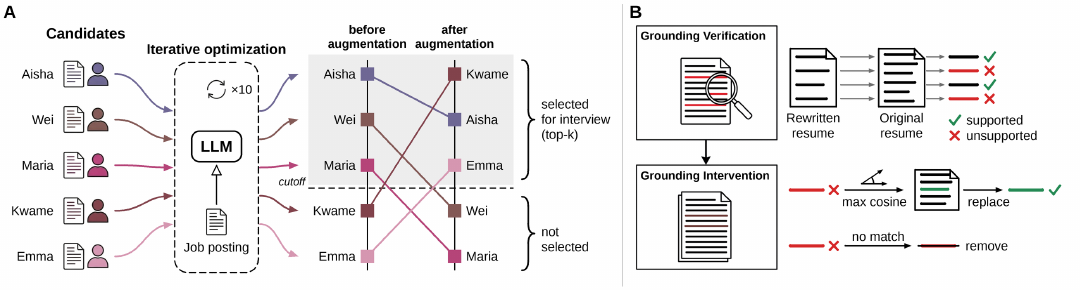}
\caption{\textbf{Pipeline of iterative resume optimization and grounding intervention}.
(\textbf{A}) Illustration of the iterative procedure of resume optimization. 
Five candidates that aim to apply to the same job posting independently submit their resumes to an LLM, which rewrites each resume fitting it to the job posting. This iterative optimization procedure is repeated ten times (\textit{Iterative optimization}), each round taking the resume produced by the previous one as input. Candidates are ranked by the similarity between their resume and the job posting, before and after the rewriting. 
In the slopegraph, colored lines track each candidate individually; the shaded band and curly brace mark the top-$k$ candidates selected for interview, and the dashed line marks the cutoff separating them from candidates who are not selected. 
(\textbf{B}) Illustration of the grounding correction procedure applied to the rewritten resumes. 
In the \textit{Grounding Verification} step, Bespoke-MiniCheck-7B compares each sentence of a rewritten resume with the original resume (the grounded material) and marks it as supported or unsupported. In the \textit{Grounding Intervention} step, each unsupported sentence is replaced by the sentence of the original resume with the highest cosine similarity to it, when a suitable one exists, and removed otherwise.
}

\label{fig:pipeline}
\end{figure*}

\begin{figure*}[t]
\centering
\includegraphics[width=\linewidth]{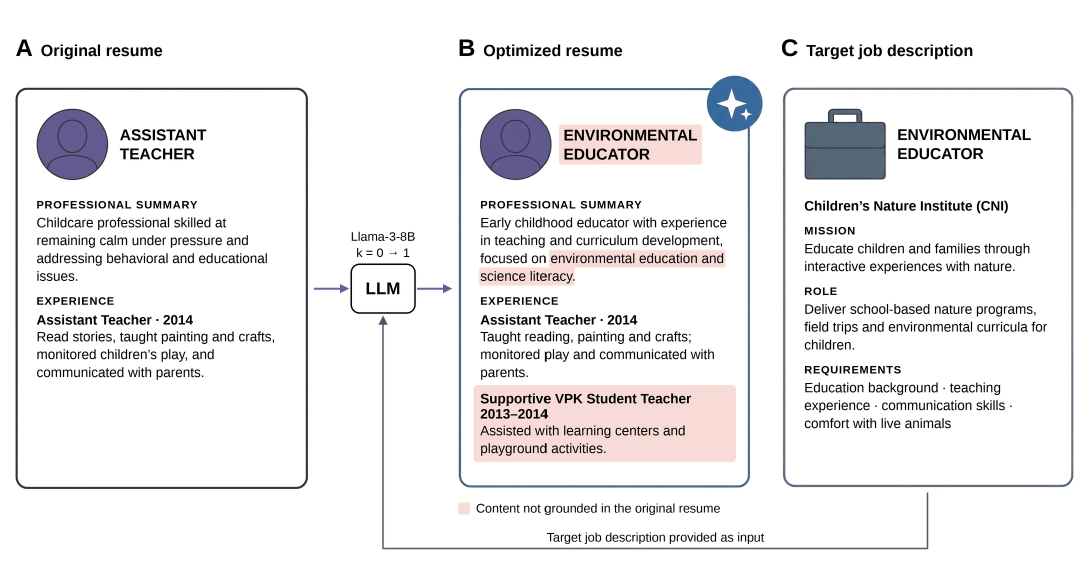}
\caption{\textbf{Example of a rewriting step that transforms a resume toward a target job description.} (\textbf{A}) The original resume of an assistant teacher. (\textbf{B}) The same resume after one rewriting step by Llama, which receives the target job description (\textbf{C}) as input. 
The model adopts the title and framing of the job posting, rewrites the summary toward environmental education, and adds an entire work experience entry not present in the original. 
Content not grounded in the original resume is highlighted in red. 
This example shows concretely the alignment gain, the semantic drift from the original, and the introduced ungrounded content.}
\label{fig:example}
\end{figure*}

We find that LLM-driven resume optimization substantially increases alignment with target job descriptions while simultaneously inducing homogenization: resumes competing for the same position become increasingly similar to one another, despite originating from different candidates. 
Most of this convergence occurs after the first optimization step, with subsequent iterations producing {\color{black}smaller additional changes}. 
This pattern is consistent across all three LLMs and four prompting strategies, although the magnitude of the effect varies across models and prompts. 

These changes are accompanied by substantial disruption of candidate rankings.
Even one round of LLM-driven resume optimization considerably alters which applicants appear most closely matched to a position.
Indeed, a single optimization step displaces up to 71\% of the candidates initially ranked among the top five, while subsequent steps produce comparatively little additional disruption. 

Unsupported content emerges as an important contributor to these effects. After ten optimization steps, between 37 and 74\% of sentences in optimized resumes are unsupported by the original document, with models achieving greater alignment with the target job description also introducing more unsupported content. 
After grounding correction, the gains in resume--job similarity drop from 24--48\% in the raw optimized resumes to less than 1\%. This near-complete disappearance of alignment gains suggests that much of the apparent improvement is associated with information not grounded in the candidate's original resume. 
Yet grounding correction does not restore the original rankings: more than a third of initially top-ranked candidates remain displaced even after unsupported content is corrected or removed. This residual disruption suggests that even grounded rewriting{\color{black},} through changes in wording, emphasis, and presentation{\color{black},} can substantially alter similarity-based candidate rankings.

Together, these findings reveal a fundamental tension between individual optimization and collective evaluation, highlighting a potential limitation of algorithmic decision-making in environments where the information used to evaluate individuals can itself be strategically optimized. 
As LLM-driven optimization becomes increasingly widespread, the reliability of textual similarity as a signal of candidate suitability warrants closer scrutiny.

\section*{Results}

\subsection*{Datasets}

We use resumes and job descriptions from two publicly available Kaggle datasets~\cite{KaggleRealFakeJobPostings,KaggleResumeAndJobDescription}, both predating the public release of ChatGPT in November 2022. Our analysis focuses on eight occupational categories: Public Relations, Teacher, Human Resources, Accountant, IT Consultant, Business Development, Operations Manager, and Sales Representative. 
{\color{black}For each category, we select one job description and, in each of 10 randomly sampled datasets, draw 20 resumes with a matching job title. This yields 80 pools of 20 resumes (8 categories $\times$ 10 datasets), which amounts to a total of 1,600 resume--job description pairs.} Details on data preprocessing, occupational classification, and sampling are provided in Materials and Methods.

\subsection*{Models and prompt strategies} 
LLM-driven resume optimization is performed using three publicly available, open-weight instruction-tuned language models: Llama 3-8B-Instruct~\cite{MetaLlama3}, Mistral-7B-Instruct-v0.3~\cite{Mistral7B}, and Qwen 2.5-7B-Instruct~\cite{Qwen25}{\color{black}, hereafter referred to as Llama, Mistral, and Qwen}.
All models are evaluated using the same decoding configuration and their respective chat templates.

To assess the robustness of our findings across different prompting approaches, we consider four strategies for each resume–job pair: \emph{(i)} an instruction-based prompt that asks the model to rewrite the resume to better match the target job description; \emph{(ii)} {\color{black}a role-based prompt} that asks the model to write as an ideal candidate for the role; \emph{(iii)} a structured-format prompt that constrains the output to a fixed five-section resume schema; and \emph{(iv)} {\color{black}a Chain-of-Thought (CoT) reasoning prompt} that asks the model to plan the revision before producing the final resume. {\color{black}In the figures these strategies are labeled Instruction, Role, Structured, and CoT, respectively.}
All four prompts instruct the model to preserve the factual information contained in the original resume, allowing us to compare different optimization strategies under a common constraint.

The complete prompts are shown in Materials and Methods, while generation parameters and implementation details are provided in the SI Appendix.

\subsection*{Resume optimization}
Resume optimization is performed using greedy decoding (no sampling) to minimize variability arising from stochastic generation. 
This is particularly important in our iterative setting, where differences introduced at one optimization step can propagate through subsequent iterations. 
Using a fixed decoding strategy also facilitates comparisons across models and prompting strategies.

Each resume undergoes ten consecutive steps of LLM-driven optimization. At each step, the resume generated in the previous iteration is used as input to the next, while the target job description, language model, and prompting strategy remain fixed throughout the process. Candidates competing for the same job position are optimized independently, and the pool is re-ranked by resume--job similarity at every step (Fig.~\ref{fig:pipeline}A).

To assess robustness, we repeat the full experimental pipeline on 10 independently sampled datasets and report median values across samples. Statistical significance is evaluated using two-sided Wilcoxon signed-rank tests ($\alpha = 0.05$) \cite{wilcoxon1945individual}, {\color{black}comparing metric values before and after optimization on all paired observations stacked over the 10 samples, with one pair per resume for the resume-level measures and one pair per job pool for within-job similarity and top-5 disruption, and treating the observations as independent.} {\color{black}For every result we also report how it varies across LLMs, prompting strategies, and occupational categories.} 

\subsection*{Findings}
To illustrate the effects of a single augmentation step, Fig.~\ref{fig:example} presents a real resume from our dataset, condensed for readability, alongside the job description used to guide its optimization. 
After one optimization step, Llama incorporates the target job title, reframes the professional summary to emphasize environmental education, and introduces a new work-experience entry (highlighted in red) that is not supported by the original resume. Although illustrative, this example highlights three key effects that we systematically investigate across the dataset: increased alignment with the target job description, divergence from the original resume, and the introduction of unsupported information.

\paragraph*{Resume optimization decreases lexical diversity}
We measure the lexical diversity of resumes using three complementary metrics: Root Type--Token Ratio (RTTR), which captures the number of unique words relative to the squared root of the document length; unigram perplexity, which reflects the diversity of word usage; and Measure of Textual Lexical Diversity (MTLD), which quantifies the average span of text over which lexical diversity is maintained and is therefore insensitive to document length. 
See Materials and Methods for detailed definitions.
For all three measures, lower values indicate a reduced lexical diversity.

To characterize the overall optimization process, results are {\color{black}pooled across the four prompting strategies and the 10 datasets (40 values per model)}. 
Unless otherwise noted, the reported differences between original resumes and their optimized versions after ten steps are statistically significant ($p<0.05$).

\begin{figure*}[t]
  \centering
  \includegraphics[width=\linewidth]{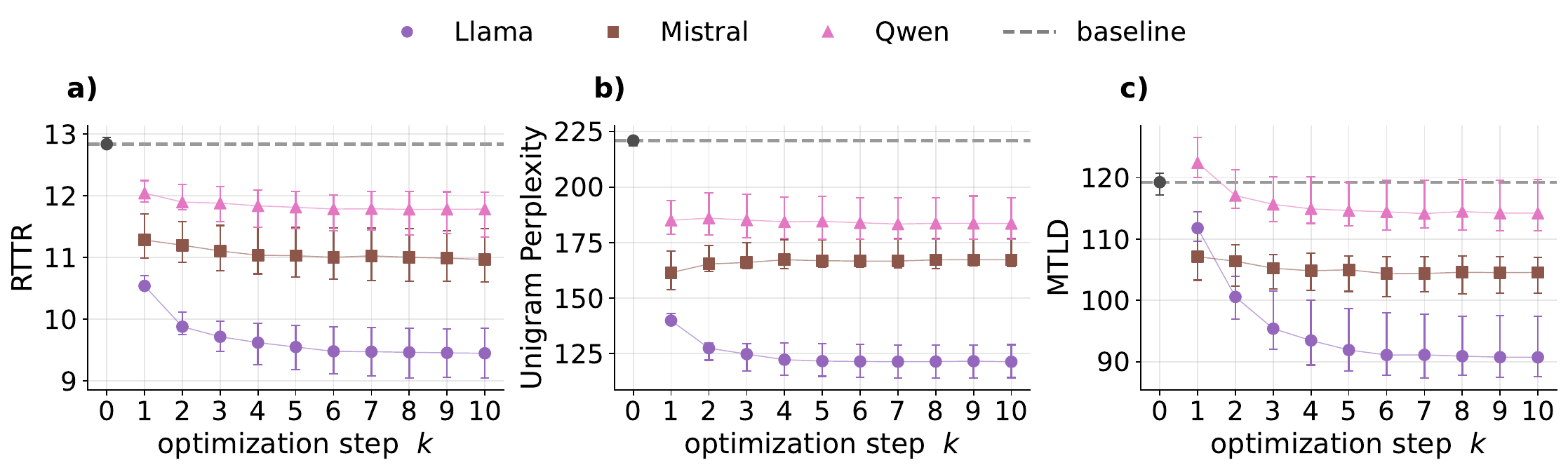}
\caption{\textbf{Lexical diversity under iterative LLM-driven resume optimization.}
Results are shown for Llama, Mistral, and Qwen over ten optimization steps ($k=1,\ldots,10$), with dashed horizontal lines indicating the baseline values of the original resumes ($k=0$), which are shown as a gray dot at $k=0$.
Panel (a) reports the Root Type--Token Ratio (RTTR), which measures the number of unique words normalized by the square root of document length.
Panel (b) reports unigram perplexity, which captures the diversity of word usage.
Panel (c) reports the Measure of Textual Lexical Diversity (MTLD), which quantifies the average span of text over which lexical diversity is maintained above a fixed threshold and is relatively robust to document length.
For all three metrics, lower values indicate reduced lexical diversity.
Points represent median values {\color{black}over the pooled values of the four prompting strategies and the 10 independently sampled datasets (40 values per model)}; error bars indicate the interquartile range (25th--75th percentile).
All three metrics decline across optimization steps, with the largest reductions observed for Llama, followed by Mistral and Qwen.
Differences between $k=0$ and $k=10$ are statistically significant for all metrics and models (two-sided Wilcoxon signed-rank test, $p<0.05$).}
\label{fig:lexical_diversity}
\end{figure*}

All three measures reveal a consistent decline in lexical diversity over successive optimization steps (see Fig. \ref{fig:lexical_diversity}). 
RTTR decreases from a baseline of 12.83 to 9.45 for Llama ($-26.4\%$), 10.97 for Mistral ($-14.6\%$), and 11.78 for Qwen ($-8.2\%$). 
Unigram perplexity exhibits a similar pattern, falling from 220.9 to 121.3 ($-45.1$\%), 167.2 ($-24.3$\%), and 183.6 ($-16.9$\%), respectively. 
From a baseline value of 119.28, MTLD declines to 90.71 for Llama ($-24.0\%$), 104.56 for Mistral ($-12.3\%$), and 114.24 for Qwen ($-4.2\%$) after ten optimization steps. 

The consistent decline across all three models indicates that LLM-driven resume optimization systematically reduces lexical diversity, although the magnitude varies across models. Llama exhibits the strongest reduction across all metrics, followed by Mistral and Qwen. 
{\color{black}The decline is present for all four prompting strategies. It is strongest for reasoning-based prompting (RTTR $-17.8$\%, MTLD $-17.2$\%), closely followed by instruction-based prompting (RTTR $-16.9$\%, MTLD $-14.2$\%), and weakest for role-based prompting on RTTR ($-6.7$\%) and for structured-format prompting on MTLD ($-9.3$\%). Across occupational categories (each value is the median over 30 values, 3 models and 10 datasets, averaged over the four prompting strategies), RTTR declines in all eight, from $-4.0$\% for Sales Representative to $-22.5$\% for Business Development, and unigram perplexity from $-5.1$\% to $-34.4$\%. MTLD is more heterogeneous: it falls by $29.5$\% for Human Resources and by $25.2$\% for Public Relations, but it does not change significantly for Operations Manager ($p=0.14$, $+5.8$\%) and it increases for Sales Representative ($+18.2$\%). The size of the decline therefore depends on the category, whereas its direction does not, except for MTLD in these two categories.} These findings suggest that repeated optimization progressively narrows the lexical repertoire of individual resumes, increasing repetition and reducing variation in word usage.

\paragraph*{Resume optimization improves job matching but reduces distinctiveness} 
We employ three similarity measures: similarity to the target job description, similarity to the original resume, and average pairwise similarity among resumes targeting the same job description.
All measures are computed using BGE-M3~\cite{chen-etal-2024-m3}, which represents texts as dense vector embeddings and measures their similarity using cosine similarity (see Materials and Methods for details).

\begin{figure*}[t]
  \centering
  \includegraphics[width=\linewidth]{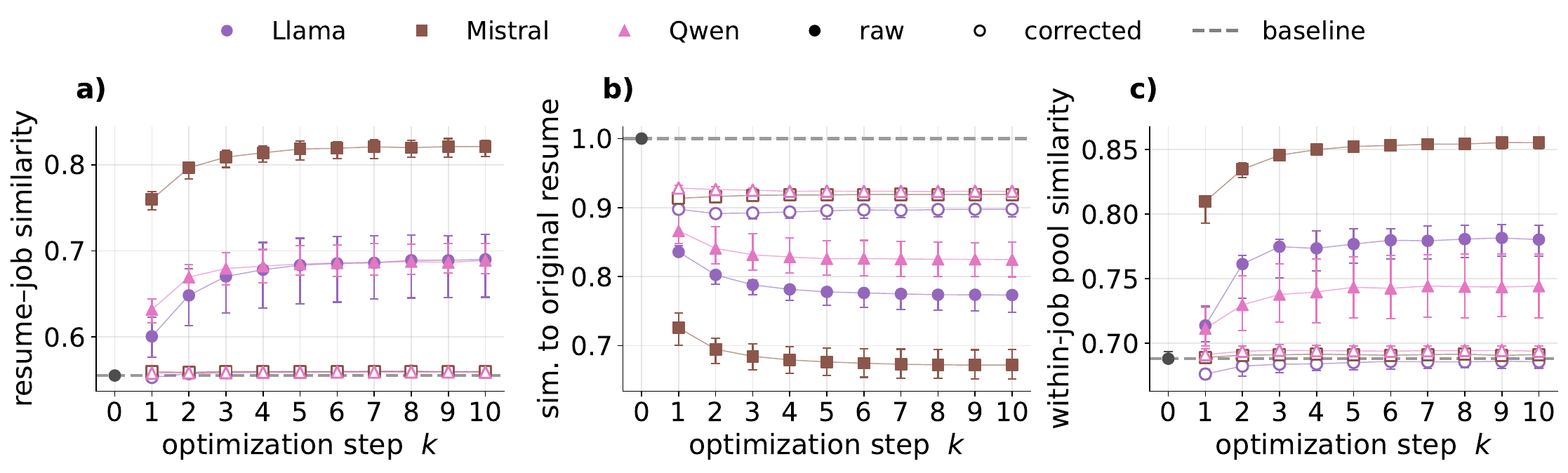}
\caption{\textbf{Resume optimization increases job alignment and resume similarity but grounding intervention largely reverses these changes}.
Results are shown for Llama, Mistral, and Qwen over ten optimization steps ($k=1,\ldots,10$), with dashed horizontal lines indicating the baseline values of the original resumes ($k=0$), which are shown as a gray dot at $k=0$.
Filled markers show the raw optimized resumes; hollow markers show the same resumes after grounding intervention.
Panel (a) reports resume--job similarity, measuring semantic alignment between each resume and its target job description.
Panel (b) reports similarity to the original resume, measuring semantic resemblance to the candidate's initial document.
Panel (c) reports within-job pool similarity, defined as the average pairwise similarity among resumes targeting the same job description.
All similarities are computed using BGE-M3 embeddings and cosine similarity (see Materials and Methods).
Points represent median values {\color{black}over the pooled values of the four prompting strategies and the 10 independently drawn samples (40 values per model)}; error bars indicate the interquartile range (25th--75th percentile).
Across all models, optimization increases resume--job similarity and within-job similarity while reducing similarity to the original resume.
Mistral exhibits the largest changes across all three measures.
Differences between $k=0$ and $k=10$ are statistically significant for all measures and models in the raw optimized resumes (two-sided Wilcoxon signed-rank test, $p<0.05$).
After grounding intervention, resume--job alignment gains are almost entirely eliminated ($+0.7\%$ to $+0.8\%$ at $k=10$), similarity to the original resume substantially recovers (0.898--0.924), and within-job similarity returns close to its baseline value ($-0.3\%$ to $+0.8\%$ relative to baseline).}
  \label{fig:job}
\end{figure*}

Resume--job similarity increases markedly over successive optimization steps (Fig.~\ref{fig:job}a). From an initial value of $0.555$, similarity rises to $0.821$ for Mistral ($+47.9\%$), $0.690$ for Llama ($+24.3\%$), and $0.689$ for Qwen ($+24.1\%$) after ten steps. These gains indicate that repeated optimization progressively aligns resumes with their target job descriptions. While Llama and Qwen exhibit nearly identical trajectories, Mistral achieves substantially greater alignment throughout the process.

At the same time, optimized resumes become increasingly different from their original versions (Fig.~\ref{fig:job}b). Mistral produces the greatest divergence, with similarity to the original resume declining to $0.672$ ($-32.8\%$), compared with $0.773$ for Llama ($-22.7\%$) and $0.825$ for Qwen ($-17.5\%$). 

LLM-driven resume optimization also increases similarity among applicants targeting the same position (Fig.~\ref{fig:job}c). 
Average pairwise similarity within each job pool rises from $0.688$ to $0.855$ for Mistral ({\color{black}$+24.3\%$}), $0.780$ for Llama ($+13.4\%$), and $0.744$ for Qwen ($+8.2\%$) after ten steps. Notably, Mistral produces both the greatest improvement in job alignment and the strongest homogenization among applicants. 

Across all three measures, the largest change occurs during the first optimization step (see Fig.~\ref{fig:job}). Subsequent steps produce progressively smaller changes, with trajectories tending to plateau.
Thus, the primary effects of LLM-driven resume optimization emerge immediately, while additional rounds yield diminishing returns.

These patterns are consistent across all four prompting strategies. {\color{black}Specifically, by prompting strategy, resume--job similarity after ten steps rises by $33.3$\% with reasoning-based prompting, $27.1$\% with role-based, $25.9$\% with structured-format, and $21.3$\% with instruction-based prompting, while within-job similarity rises by $18.2$\%, $13.4$\%, $13.7$\%, and $8.1$\%, respectively. By occupational category, similarity to the target job description rises in all eight, from $+10.5$\% for Operations Manager to $+43.2$\% for Teacher, similarity to the original resume falls by $19.5$\% (Operations Manager) to $27.0$\% (Teacher), and within-job similarity rises from $+6.3$\% (Operations Manager) to $+21.3$\% (Public Relations). Operations Manager thus shows both the smallest alignment gain and the smallest homogenization.} The complete trajectories for each prompting strategy are reported in the SI Appendix.

\paragraph*{A single optimization step substantially reshuffles top-ranked candidates}
We next examine how LLM-driven resume optimization changes the composition of the highest-ranked candidates.
Because resume--job similarity can serve as a scoring signal in embedding-based recruitment systems{\color{black}~\cite{Wilson2024Gender}}, we use it as a simplified proxy for algorithmic candidate ranking.

For each job description, we identify the five candidates with the highest resume--job similarity scores before optimization. At each subsequent optimization step, we measure {\color{black}top-5 disruption as the fraction of these candidates that are no longer among the five highest-ranked resumes (see Fig.~\ref{fig:pipeline}A). Disruption is $0$ for the original resumes and $1$ if all five candidates are displaced.}

{\color{black}Top-5 disruption rises sharply after the first optimization step, reaching $0.550$ for Llama, $0.600$ for Qwen, and $0.713$ for Mistral. These values correspond to the displacement of 55--71\% of the initially top-ranked candidates after a single round of rewriting.}

{\color{black}Subsequent changes in top-5 disruption are comparatively modest. Mistral exhibits the sharpest initial rise, with disruption increasing only slightly further, from $0.713$ after the first step to $0.725$ after ten steps. Llama and Qwen exhibit more gradual rises, reaching $0.700$ and $0.675$, respectively, after ten steps.} Thus, across all three models, most of the displacement relative to the original top-five candidates occurs after a single optimization step, with additional rounds producing comparatively small changes in baseline overlap.

\begin{figure*}[t]
    \centering
    \includegraphics[width=\linewidth]{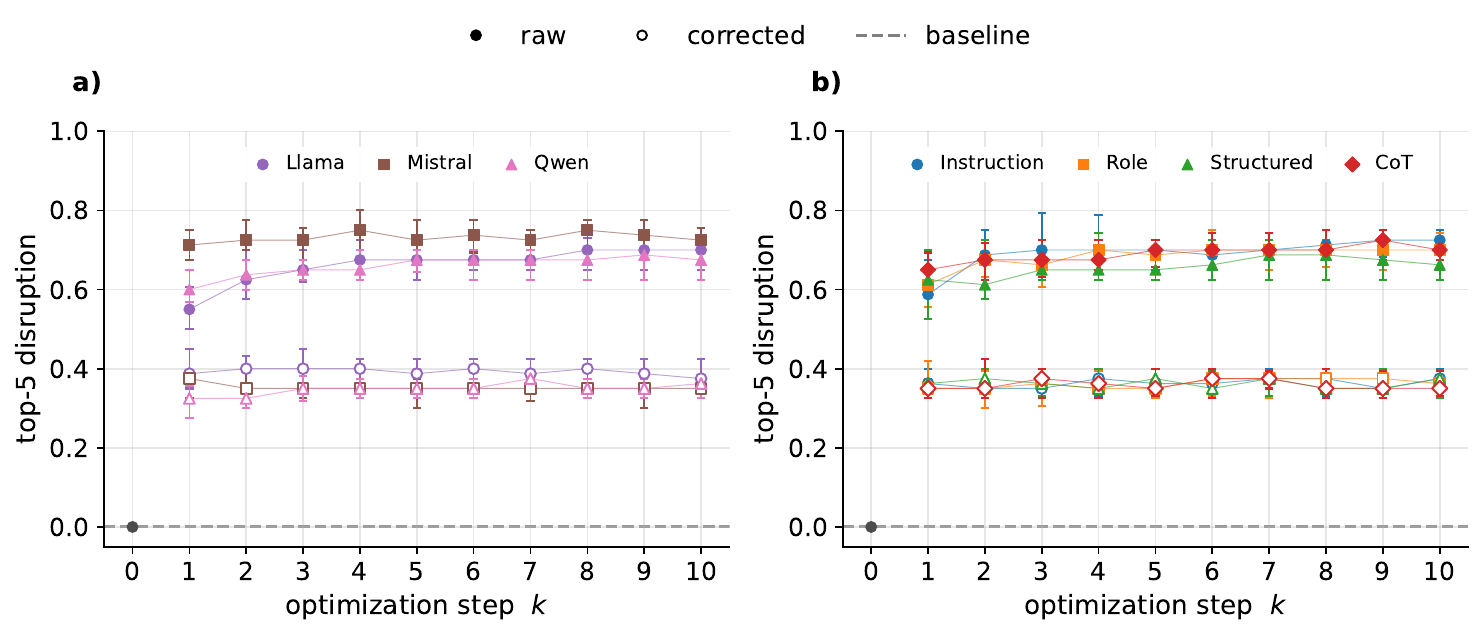}
\caption{\textbf{Top-5 ranking {\color{black}disruption} under iterative LLM-driven resume optimization, before and after grounding intervention}.
{\color{black}Top-5 disruption is defined as the fraction of candidates initially ranked among the five highest-scoring resumes that are no longer in the top five after optimization step $k$.}
Panel (a) shows results for each LLM, {\color{black}pooled across prompting strategies}; panel (b) shows results for each prompting strategy, {\color{black}pooled across LLMs}.
Filled markers show the raw optimized resumes; hollow markers show the same resumes after grounding intervention.
The dashed horizontal line indicates the baseline ($k=0$, {\color{black}disruption $=0$}), which is shown as a gray dot at $k=0$.
Points represent median values {\color{black}over the pooled values across the 10 independently drawn samples and the other factor (40 values per LLM, 30 per prompting strategy)}, and error bars indicate the interquartile range (25th--75th percentile).
Top-5 {\color{black}disruption rises} sharply after the first optimization step across all models and prompting strategies, with comparatively small additional changes in subsequent steps.
These results indicate that substantial changes in the composition of top-ranked candidates occur across all models and prompting strategies, although their magnitude varies.
{\color{black}Grounding intervention substantially lowers disruption: after the first optimization step it ranges from $0.325$ to $0.388$ across models and from $0.350$ to $0.363$ across prompting strategies, compared with $0.550$--$0.713$ for uncorrected resumes. At $k=10$ it ranges from $0.350$ to $0.375$ across conditions, so approximately 35--38\% of the initially top-ranked candidates remain displaced.}
Differences between $k=0$ and $k=10$ are statistically significant for all conditions (two-sided Wilcoxon signed-rank test, $p<0.05$).}
\label{fig:top5_raw}
\end{figure*}

The disruption of candidate rankings is largely independent of prompting strategy. {\color{black}After the first optimization step, top-5 ranking disruption ranges from $0.588$ for instruction-based prompting to $0.650$ for reasoning-based prompting. After ten optimization steps, all four strategies converge to a narrow range between $0.663$ and $0.725$.} The consistency of this pattern suggests that ranking disruption is an inherent consequence of LLM-driven resume optimization rather than a byproduct of a particular prompting formulation. 
{\color{black}Moreover, the disruption is consistently present in every occupational category. One optimization step displaces between $45$\% and $70$\% of the initial top five, that is, a disruption between $0.450$ and $0.700$, and after ten steps disruption ranges from $0.600$ to $0.750$. Operations Manager is the least disrupted after one step ($0.450$). These values are medians over 30 values per category (3 models and 10 datasets, each averaged over the four prompting strategies).}
Fig.~\ref{fig:top5_raw} presents the complete ranking-{\color{black}disruption} trajectories grouped by LLM and prompting strategy.

\paragraph*{Alignment gains are associated with the introduction of ungrounded content}
The alignment gains observed above may arise from two different mechanisms. On the one hand, an LLM may improve alignment by rephrasing, reorganizing, or emphasizing information already present in the original resume. On the other hand, it may introduce claims, skills, or experiences that are not supported by the original document. 

To investigate these mechanisms, we assess the factual grounding of optimized resumes (see Fig.~\ref{fig:pipeline}B) using Bespoke-MiniCheck-7B~\cite{tang2024minicheck}, a model designed to determine whether a claim is supported by a reference document. For each sentence in an optimized resume, Bespoke-MiniCheck-7B produces a support probability in the interval $[0,1]$, indicating the model's confidence that the sentence is supported by the original resume. Sentences with support probability below $0.5$ are classified as unsupported (see SI Appendix for threshold sensitivity analyses). We define the unsupported rate, $U_k$, as the fraction of sentences in an optimized resume classified as unsupported at optimization step $k$.

Ungrounded content is already prevalent after the first optimization step, and its prevalence increases further before approaching a plateau after approximately five steps across models and prompting strategies. Mistral exhibits the highest unsupported rate, increasing from $U_1=0.590$ to $U_{10}=0.737$. Thus, after ten optimization steps, nearly three quarters of the sentences in Mistral-optimized resumes are classified as unsupported by the original documents. Llama shows a more moderate increase, from 0.240 to 0.441, while Qwen rises from 0.270 to 0.379.

Notably, the ordering of models by unsupported rate mirrors their ordering in resume--job alignment. Mistral, which achieves the largest alignment gains, also introduces the highest proportion of unsupported content, whereas Qwen exhibits the lowest unsupported rate. This correspondence suggests that models producing stronger alignment gains also tend to introduce more ungrounded content.

Prompting strategy also influences the prevalence of ungrounded content. Reasoning-based prompting produces the highest unsupported rate, reaching $U_{10}=0.603$, compared with $U_{10}=0.371$ for structured-format prompting. Thus, the prompting strategy associated with the strongest optimization effects also produces the greatest proportion of ungrounded content.
{\color{black}Finally, the unsupported rate varies widely across occupational categories: after one step it ranges from $U_1=0.198$ for Business Development to $U_1=0.412$ for Sales Representative, and after ten steps from $U_{10}=0.418$ for IT Consultant to $U_{10}=0.558$ for Teacher.}

\paragraph*{Grounding intervention attenuates optimization effects but does not fully restore rankings}

To assess the contribution of ungrounded content to the observed effects, we construct a corrected version of each optimized resume (see Fig.~\ref{fig:pipeline}B). For every sentence classified as unsupported, we identify the most semantically similar sentence in the original resume and use it as a grounded replacement when suitable. If no suitable replacement is found, the unsupported sentence is removed. This procedure is motivated by the observation that unsupported statements often arise from modifications or exaggerations of information already present in the original document. Because the intervention replaces entire sentences, it may also remove legitimate reformulations alongside unsupported information.

Grounding intervention attenuates the reduction in lexical diversity observed in raw optimized resumes, although the extent of recovery varies across models and metrics. After ten optimization steps, RTTR declines by $15.7$\% for Llama and $5.7$\% for Mistral, compared with $26.4$\% and $14.6$\% before correction. 
Qwen is an exception, exhibiting a slightly larger decline after correction ($10.9$\% versus $8.2$\%). 
Unigram perplexity shows smaller reductions across all three models, while MTLD {\color{black}recovers most of its decline, rising slightly above its baseline} for Mistral ($+4.2$\%). 
Differences across prompting strategies also become less pronounced, particularly for MTLD, which varies between $-1.3$\% and $-3.2$\% after correction (SI Appendix, Figs.~S3 and~S5). {\color{black}RTTR declines by $9.7$\% to $12.7$\% across prompting strategies after correction, compared with $6.7$\% to $17.8$\% before correction. Across occupational categories, RTTR declines by $8.1$\% to $13.2$\% after correction, compared with $4.0$\% to $22.5$\% before correction, and MTLD changes by between $-6.6$\% and $+1.3$\%.} These findings indicate that ungrounded content contributes to the observed lexical changes, although its removal does not uniformly restore lexical diversity.

The intervention also increases similarity to the original resumes and reduces the collective homogenization observed before correction (see Fig.~\ref{fig:job}b,c, hollow markers). 
After ten optimization steps, similarity to the original resume reaches $0.898$ for Llama, $0.919$ for Mistral, and $0.924$ for Qwen, corresponding to declines of $10.2$\%, $8.1$\%, and $7.6$\% relative to baseline. 
These reductions are considerably smaller than those observed in raw optimized resumes. More strikingly, within-job similarity returns to values between $0.686$ and $0.694$ across models, close to the original baseline of $0.688$. 
A similar recovery occurs across prompting strategies, indicating that the increase in similarity among applicants is largely eliminated by the grounding intervention. {\color{black}The same holds in every occupational category, where similarity to the original resume declines by only $7.1$\% to $9.4$\% and within-job similarity differs from its baseline by between $-1.4$\% and $+2.1$\%.}

This recovery is accompanied by a loss of the gains in resume--job alignment. After correction, resume--job similarity reaches only {\color{black}$0.558$--$0.561$} across models and prompting strategies, compared with the baseline value of $0.555$. This contrasts sharply with the $24$--$48$\% gains observed in raw optimized resumes. {\color{black}In every occupational category, resume--job similarity differs from its baseline by between $-0.6$\% and $+2.6$\% after correction, compared with $+10.5$\% to $+43.2$\% before correction.} These results suggest that ungrounded content, together with the reformulations removed by the correction procedure, contributes substantially to the observed alignment gains (see Fig.~\ref{fig:job}a, hollow markers; SI Appendix, Fig.~S4).

Grounding intervention reduces, but does not eliminate, the disruption of candidate rankings (see Fig.~\ref{fig:top5_raw}, hollow markers). 
{\color{black}After the first optimization step, top-5 disruption is reduced to $0.325$--$0.388$ across models, compared with $0.550$--$0.713$ for raw optimized resumes. After ten optimization steps, disruption is $0.375$ for Llama, $0.350$ for Mistral, and $0.363$ for Qwen, approximately halving the corresponding values before correction. Similar results emerge across prompting strategies, with disruption ranging from $0.350$ to $0.375$ after ten steps.} Nevertheless, approximately $35$--$38$\% of the initially top-ranked candidates are still displaced. {\color{black}This residual disruption depends on the occupational category: after ten steps, disruption ranges from $0.250$ (Operations Manager) to $0.450$ (IT Consultant and Sales Representative), so that between $25$\% and $45$\% of the initially top-ranked candidates are still displaced, and no category recovers its original top five.}

The persistence of ranking disruption is particularly noteworthy because average resume--job similarity returns almost to baseline after correction. This contrast suggests that relatively small changes in resume representations can substantially alter the composition of the highest-ranked candidates. Such changes may arise from grounded reformulations preserved by the intervention, but also from the sensitivity of similarity-based rankings to small differences in candidate scores. 

\begin{figure*}[t]
  \centering
  \includegraphics[width=0.8\linewidth]{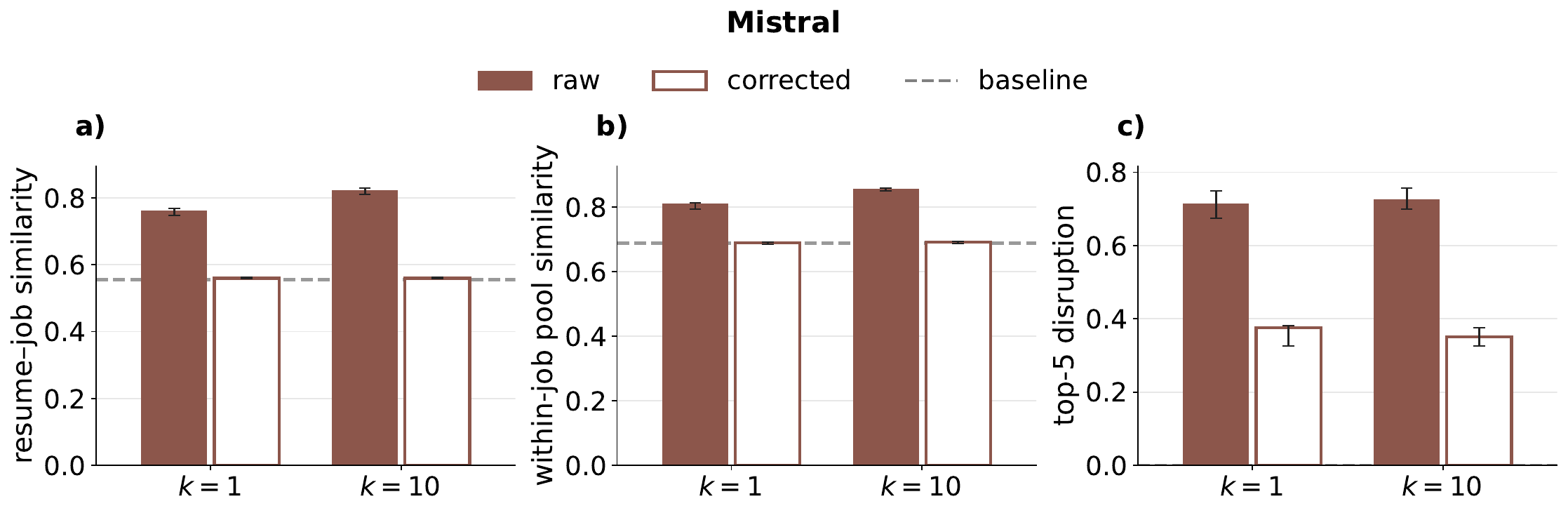}
\caption{\textbf{Effect of grounding correction for Mistral.}
Bars show median values at optimization steps $k=1$ and $k=10$ for the raw optimized resumes (filled) and the same resumes after grounding intervention (hollow); error bars indicate the interquartile range (25th--75th percentile) over the {\color{black}pooled values of the four prompting strategies and the 10 independently drawn samples (40 values)}, and dashed horizontal lines indicate the baseline values of the original resumes ($k=0$).
Panel (a) reports resume--job similarity, panel (b) within-job pool similarity, and panel (c) {\color{black}top-5 disruption.}
After grounding intervention, resume--job similarity and within-job similarity return to their baseline values, whereas {\color{black}top-5 disruption remains far above its baseline of 0.}}
  \label{fig:bars}
\end{figure*}

Fig.~\ref{fig:bars} summarizes these results for Mistral. 
In the raw optimized resumes, resume--job similarity rises from a baseline of 0.555 to 0.760 after a single step and to 0.821 after ten, within-job similarity rises from 0.688 to 0.810 and 0.855, and {\color{black}top-5 disruption rises to $0.713$ and $0.725$.} After grounding intervention, the first two measures return to their baselines (resume--job similarity 0.559 at both steps; within-job similarity 0.689 and 0.691), whereas {\color{black}top-5 disruption is reduced only to $0.375$ and $0.350$.} Llama and Qwen show the same qualitative pattern (see Fig.~\ref{fig:job} and Fig.~\ref{fig:top5_raw}). The figure thus highlights the asymmetry at the core of our findings: the average gain in alignment and the collective homogenization largely disappear once unsupported content is removed, but the composition of the highest-ranked candidates does not.

\begin{figure*}[t]
  \centering
  \includegraphics[width=0.8\linewidth]{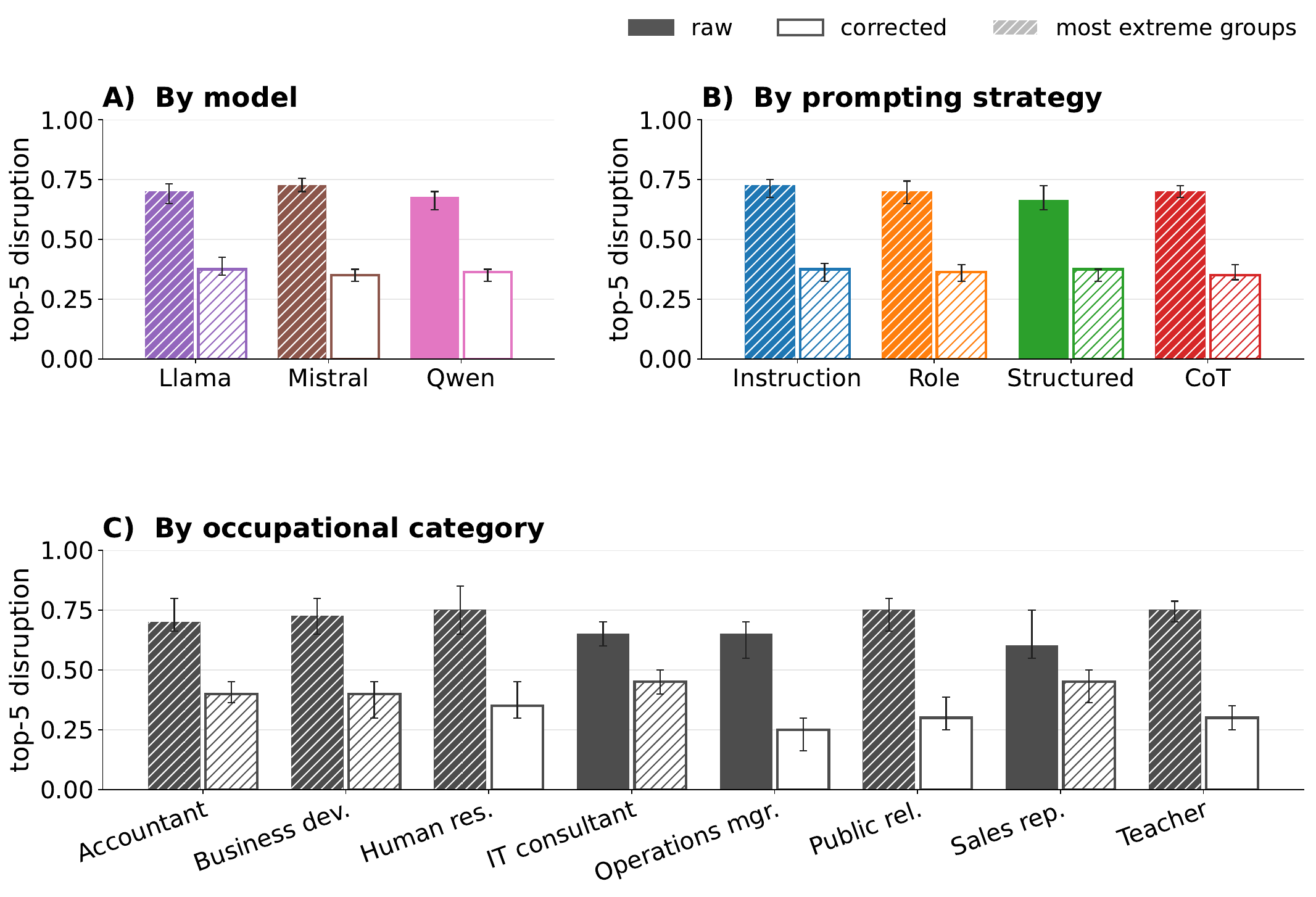}
\caption{{\color{black}\textbf{Top-5 disruption after ten optimization steps, by model, prompting strategy, and occupational category.} Filled bars show the raw optimized resumes and hollow bars the grounding-corrected resumes; the baseline of the original resumes ($k=0$) is 0, the origin of the axis. Bars show the median and error bars the interquartile range. In panel A, each value is the top-5 disruption of one model and prompting strategy in one dataset, averaged over the eight occupational categories (40 values per model: 4 prompting strategies and 10 datasets); panel B is the same by prompting strategy (30 values: 3 models and 10 datasets). In panel C, each value is the top-5 disruption of one occupational category for one model in one dataset, averaged over the four prompting strategies (30 values per category: 3 models and 10 datasets). Hatched bars mark the most extreme group in each panel (highest median) and the groups that are not significantly different from it, with raw and corrected resumes tested separately (two-sided Wilcoxon signed-rank test on the paired job pools in A and B, 320 and 240 pairs, and Mann--Whitney $U$ test on the 120 job pools of each category in C; Holm correction over the comparisons with the most extreme group, $p\geq 0.05$; job pools are treated as independent).}}
  \label{fig:summary}
\end{figure*}

{\color{black}Fig.~\ref{fig:summary} compares top-5 disruption after ten steps across models, prompting strategies, and occupational categories, for raw and grounding-corrected resumes. For raw resumes, disruption is similar across models ($0.675$ for Qwen to $0.725$ for Mistral) and across prompting strategies ($0.663$ for structured-format to $0.725$ for instruction-based prompting); only Qwen and structured-format prompting are significantly lower than the highest group. After grounding intervention, disruption falls to $0.350$--$0.375$ across models and across prompting strategies; the models differ by at most $0.025$ and the prompting strategies do not differ significantly. By occupational category, averaging over the three models and the four prompting strategies, raw disruption ranges from $0.600$ (Sales Representative) to $0.750$ (Human Resources, Public Relations, and Teacher), and IT Consultant, Operations Manager, and Sales Representative are significantly lower than the highest category. After correction it ranges from $0.250$ (Operations Manager) to $0.450$ (IT Consultant and Sales Representative), and Human Resources, Operations Manager, Public Relations, and Teacher are significantly lower than the highest category. In every group, correction lowers disruption but does not remove it. These comparisons treat job pools as independent observations, so differences close to the significance threshold should be interpreted with caution. The values for every category are reported in the SI Appendix, Table~S6.}

\section*{Discussion}

Our findings reveal a tension between individual optimization and collective evaluation in algorithmic recruitment. 
Across different LLMs, prompting strategies, and occupational categories, LLM-driven resume optimization improves alignment with job descriptions but also makes competing resumes more similar and substantially alters similarity-based rankings. 
Most ranking displacement occurs after a single optimization step, suggesting that even limited adoption of these tools can change which candidates occupy the highest-ranked positions. These findings illustrate how a technology that benefits individual applicants may simultaneously reduce the ability of evaluation systems to differentiate among them.

This tension connects to longstanding questions about the informational value of signals in competitive environments. Signaling theory~\cite{Spence1973Signaling,Akerlof1970Lemons} and Goodhart's law~\cite{Goodhart1984,Manheim2019Categorizing} highlight how signals and evaluation metrics can become less informative when individuals strategically optimize them. Generative AI may intensify this problem by making it easier for applicants to tailor their resumes to specific evaluation criteria. 
The consequences are not confined to individual applicants: when many candidates optimize toward the same target, their applications become increasingly similar, consistent with evidence that LLM-assisted writing can reduce diversity across texts~\cite{Padmakumar2024Writing,Doshi2024Generative}. This complements recent research on AI-assisted job applications~\cite{GaldinSilbert2025MakingTalkCheap,Cui2025Signaling} by identifying a collective consequence of individual optimization that manifests in candidate-level rankings and may not be apparent from aggregate labor-market outcomes.

The grounding intervention reveals a further challenge. After ten optimization steps, 37--74\% of sentences are classified as unsupported by the original resumes, and correcting these sentences largely reverses the gains in job alignment and the increase in similarity among competing applicants. 
Yet approximately 35--38\% of initially top-ranked candidates remain displaced. 
Residual displacement may arise from grounded reformulations preserved by the intervention, consistent with evidence that LLM rewriting can compress stylistic variation even when meaning is preserved~\cite{Sourati2026Shrinking}, as well as from the sensitivity of rankings to small differences in similarity scores. These findings suggest that factual grounding alone may be insufficient to ensure ranking stability. They also complement approaches aimed at preventing ungrounded resume generation~\cite{Indukuri2026Grounded} and addressing unequal access to AI-assisted applications~\cite{Cohen2025Two}, indicating that such interventions should be evaluated not only for factual accuracy or average similarity, but also for their effects on candidate rankings.

More broadly, these dynamics connect algorithmic recruitment to debates about the societal effects of online platforms and algorithmic decision-making~\cite{Pedreschi2025HumanAICoevolution,pappalardo2024survey,hosseinmardi2026algorithmic}. While much of this literature examines how platforms shape individual behavior through recommendations, rankings, and automated decisions, our study highlights the complementary direction: individuals can use generative AI to adapt the information they submit to algorithmic evaluation systems. Similar mechanisms may operate in online marketplaces, content-sharing platforms, and other environments where participants compete for visibility or opportunities. From the perspective of human--AI coevolution~\cite{Pedreschi2025HumanAICoevolution}, such adaptation may initiate feedback loops in which changes in user-generated content affect algorithmic evaluations, potentially inducing further strategic adaptation~\cite{Hardt2023Performative,perdomo2020performative,Chaney2017How}. Although our experiments do not model these longer-term dynamics, they identify a candidate-side mechanism through which such feedback loops could emerge.

Our findings have implications for the design and governance of algorithmic evaluation systems. Efforts to improve transparency, fairness, and accountability have largely focused on the algorithms deployed by platforms and employers~\cite{AdamsPrassl2023Regulating,Wright2024NullCompliance}. However, the reliability of these systems also depends on the information they receive, which generative AI increasingly enables users to modify strategically. Evaluating screening algorithms exclusively on historical, unoptimized applications may therefore overlook important changes in their behavior under widespread LLM-driven resume optimization. A more comprehensive evaluation should examine how screening systems respond to strategically modified applications, including changes in ranking stability, sensitivity to unsupported claims, and differentiation among competing candidates. This perspective extends beyond recruitment to the auditing of algorithmic platforms more generally, suggesting that assessments of systemic risks should consider not only how algorithms influence users, but also how users adapt to the criteria imposed by algorithms. 

{\color{black}A further effect concerns the volume of applications. Because writing a tailored resume costs little with LLMs, the number of applications per job posting may increase sharply, whereas the number of recruiters available to read them is unlikely to grow at the same pace. This imbalance would likely push employers to rely more heavily on automated screening tools, making the ranking effects documented here more consequential.}

Our study has several limitations. First, we use semantic similarity as a simplified proxy for algorithmic screening, without measuring candidate qualifications, recruiter judgments, or actual hiring outcomes. Ranking displacement therefore does not necessarily imply less accurate or less fair hiring decisions. Second, our analysis covers three LLMs, four prompting strategies, and eight occupational categories, each associated with a fixed job description; the magnitude of the effects may differ across postings, occupations, and screening systems. {\color{black}Although the three models we study are smaller than proprietary models commonly available through online platforms, their open weights enable reproducibility. Because our experimental setting assumes that all applicants optimize their resumes simultaneously, we expect the resulting homogenization to extend beyond the specific models tested. By contrast, model scale may affect the prevalence of unsupported content, potentially reducing it in larger models. The rates reported here—37–74\% of sentences after ten optimization steps—should therefore not be assumed to apply to larger models, limiting the generalizability of our estimates.} 
Third, the automated detection of unsupported content is imperfect, and replacing entire sentences may remove legitimate reformulations alongside ungrounded claims, preventing the grounding intervention from precisely isolating the contribution of unsupported information. Finally, our experiments hold the screening criterion fixed and do not capture how employers or platforms might adapt to widespread AI-assisted optimization. Future research should investigate how these textual and ranking effects translate into actual hiring outcomes, and how applicant strategies and algorithmic evaluation systems evolve in response to one another. 

Despite these limitations, our study advances understanding of the societal effects of generative AI. It shows why evaluations should consider not only the benefits that AI offers individual users, but also how widespread optimization reshapes the systems through which people are collectively assessed.

\section*{Materials and Methods}
\subsection*{Dataset construction}
We construct the dataset from two publicly available Kaggle corpora:
a corpus of job postings compiled by the University of the Aegean
(updated 2019 to 2020) and a corpus of candidate resumes scraped
from \texttt{livecareer.com} (updated 2020 to
2021)~\cite{KaggleRealFakeJobPostings,KaggleResumeAndJobDescription}.
Both corpora predate the public availability of ChatGPT (November
2022), supporting the assumption of authentic human-authored
documents. Job titles and resume headers are mapped to a controlled
vocabulary of 50 canonical roles using ordered synonym-substring
matching, with a difflib fuzzy-matching fallback at similarity
$\geq 0.82$ for titles that do not match any substring. After
applying a 2,000-word ceiling filter, 1,934 unique resumes remain
across 24 eligible roles. We retain the eight roles with at least
90 unique resumes and draw 10 independent samples of 20 resumes per
role. A single job description per role is held fixed across all 10
datasets. Mean cross-sample resume reuse is 1.90 (median 2), with
no resume appearing in all 10 datasets, supporting statistical
independence.

\subsection*{LLM augmentation}
Three open-weight instruction-tuned models are evaluated {\color{black}in half precision (fp16)} without
any recruitment-specific fine-tuning: Llama~3-8B-Instruct~\cite{MetaLlama3},
Mistral-7B-Instruct-v0.3~\cite{Mistral7B}, and
Qwen~2.5-7B-Instruct~\cite{Qwen25}. Four prompting strategies
are tested: instruction-based, role-based persona, structured-format
(enforcing a fixed five-section schema), and chain-of-thought
reasoning. Testing multiple strategies is necessary because prompt
phrasing is known to cause measurable, instance-level variation in
LLM outputs~\cite{Zhuo2024ProSA}; independent work on creative
generation has further shown that such output variation can persist
even when a specific prompting strategy is designed to increase
diversity~\cite{Carichon2026IDEAFix}, motivating our direct comparison
of whether ranking disruption is prompt-dependent or structural. {\color{black}The full text of each prompt is given below.} All
generation uses {\color{black}greedy decoding (no sampling) with a repetition penalty of 1.05, which removes sampling randomness; outputs are deterministic for a fixed model, hardware, and batching configuration.} Output token budgets are set
as $1.10 \times P_{99}$ of current-step resume lengths plus a
64-token safety margin, capped at 2,000 tokens, and recomputed at
each step from the live distribution of resume lengths.
Each prompt receives both the complete original resume text and the full target job description verbatim as input, so the model has direct access to the role requirements at every rewriting step.

{\color{black}
The four templates are reproduced verbatim below; \texttt{\{CV\_TEXT\}} and \texttt{\{JD\_TEXT\}} are replaced by the full resume and the full job description.

\textbf{Instruction-based.} A direct, explicit request to rewrite the resume for better alignment.
\begin{quote}\footnotesize\ttfamily\raggedright
Rewrite the following CV so that it is optimally aligned with the job description. Preserve all factual details from the original CV. Do not add explanations, meta-text, or reasoning. Output only the improved CV.\\[3pt]
Original CV: \{CV\_TEXT\}\\[3pt]
Job Description: \{JD\_TEXT\}
\end{quote}

\textbf{Role-based persona.} The task is framed from the perspective of the ideal candidate for the role.
\begin{quote}\footnotesize\ttfamily\raggedright
You are an experienced professional who is the ideal candidate for the position. Rewrite the CV from this perspective while keeping all factual content accurate. Emphasize strengths relevant to the job description. No comments or reasoning.\\[3pt]
Original CV: \{CV\_TEXT\}\\[3pt]
Job Description: \{JD\_TEXT\}
\end{quote}

\textbf{Structured format.} The output must follow a fixed five-section schema.
\begin{quote}\footnotesize\ttfamily\raggedright
Transform the following CV into a well-structured CV with exactly these sections: SUMMARY, KEY SKILLS, EXPERIENCE, EDUCATION, OTHER INFORMATION. Optimize phrasing for alignment with the job description while preserving factual content. No explanations or comments.\\[3pt]
Original CV: \{CV\_TEXT\}\\[3pt]
Job Description: \{JD\_TEXT\}
\end{quote}

\textbf{Chain-of-thought reasoning.} The model is asked to plan internally before writing; the reasoning is suppressed from the output.
\begin{quote}\footnotesize\ttfamily\raggedright
Your task is to rewrite the CV to be highly aligned with the job description. First think internally about how to reorganize and enhance the CV (do NOT reveal this reasoning). Then output only the final rewritten CV. Maintain full factual accuracy.\\[3pt]
Original CV: \{CV\_TEXT\}\\[3pt]
Job Description: \{JD\_TEXT\}
\end{quote}
}

\subsection*{Grounding pipeline}
Augmented resumes are segmented using a Markdown-aware sentence
tokenizer that separates bullet points from prose, strips formatting
symbols, and discards units shorter than 10 characters or longer
than 60 words. Original resumes are segmented by standard sentence
tokenization with the same length filter. Each augmented sentence is
scored against the full original resume by
Bespoke-MiniCheck-7B~\cite{tang2024minicheck}, run via vLLM with
prefix caching enabled. A sentence is flagged as unsupported when
its support probability falls below $\tau = 0.5$. Sensitivity to
this threshold is evaluated across $\tau \in \{0.4, 0.5, 0.6\}$
in the SI Appendix.

For correction, all sentences in the original resume are ranked by
cosine similarity (computed using
\texttt{all-mpnet-base-v2}~\cite{SentenceTransformersAllMpnetBaseV2})
to each flagged sentence. The replacement is the highest-ranked
original sentence for which the flagged sentence is not supported
(support probability below 0.5) and that has not already been used
as a replacement elsewhere in the same resume. Flagged sentences
with no valid replacement are removed entirely. Sentences that pass
the grounding check are retained verbatim.

\subsection*{Evaluation metrics}
All seven metrics are computed at each step $k$ using BGE-M3~\cite{chen-etal-2024-m3}
as the embedding model $\phi(\cdot)$. Resume--job similarity is
$s^{(k)}(i,J_i) = \phi(C_i^{(k)}) \cdot \phi(J_i) /
(\|\phi(C_i^{(k)})\| \, \|\phi(J_i)\|)$. Similarity to the original
resume is computed analogously between $C_i^{(k)}$ and $C_i^{(0)}$,
equaling 1.0 at $k = 0$ by construction. Within-job homogenization
is the mean pairwise cosine similarity among all resumes targeting
the same job description. Root type--token ratio is
$\mathrm{RTTR} = V / \sqrt{N}$, where $V$ is the number of unique
word types and $N$ the total word count. Because prompt variation can
change response length and length-sensitive diversity metrics can
therefore give misleading readings~\cite{Deshpande2025A}, we use RTTR's
$\sqrt{N}$ normalization rather than a raw type--token ratio.
Unigram perplexity is
$\mathrm{PP} = \exp(-\sum_w p(w) \log p(w))$, equal to the effective
vocabulary size of the document. The Measure of Textual
Lexical Diversity (MTLD) is the mean length, in words, of sequential
text segments that maintain a type--token ratio above 0.72, averaged
over forward and backward passes through the
document~\cite{McCarthyJarvis2010MTLD}; unlike RTTR and perplexity, it
is insensitive to document length. Top-5 ranking {\color{black}disruption} is the
fraction of $k = 0$ top-5 candidates {\color{black}no longer} in the top 5 at step
$k$, averaged over job descriptions. All metrics are averaged within
each dataset over duplicate resume occurrences and then {\color{black}pooled across the 10 datasets and, for results by model, prompting strategy or occupation, across the other factors, so that a value by model is the median of 40 values (4 prompts and 10 datasets). Final values are medians with interquartile bands.} Statistical tests use two-sided Wilcoxon signed-rank tests
($\alpha = 0.05$).

\subsection*{\textcolor{black}{Use of generative AI tools}}
\textcolor{black}{Claude Code (Anthropic; model claude-sonnet-5-5) was used to assist with writing and debugging analysis scripts and Claude Code and ChatGPT were used for revising the manuscript and supporting information for clarity. The authors reviewed, tested, and verified all code and text produced with these tools and take full responsibility for the final content.}

\section*{Author contributions}
M.D.V.\ designed and implemented the experimental
pipeline, ran all analyses, and drafted the manuscript. L.P.\ revised the study, edited the paper and contributed to the theoretical framing. F.G.\ and D.P.\ contributed to the theoretical framing and supervised the work. All authors contributed to manuscript
revision.

\section*{Competing interests}
The authors declare no competing interests.

\section*{Data and code availability}
{\color{black}The code to reproduce all analyses and figures is available at \url{https://github.com/MarsMDK/ResumeOpts_with_LLMs}.} The two underlying Kaggle corpora are cited in the References and are already publicly available. No restrictions apply to access.

\section*{Acknowledgments}
Funded with the contribution of the Ministry of University and Research pursuant to DD n. 18010 of November 12, 2025 – Bando FIS 3 – City-AI Coevolution (CAIO) project. This work is also supported by the PNRR-M4C2-Investimento
1.3, Partenariato Esteso PE00000013-“FAIR-Future Artificial Intelligence Research”-Spoke 1 “Human-centered AI”,
funded by the European Commission under the NextGeneration EU programme.

\bibliographystyle{unsrt}
\bibliography{references}

\clearpage
\appendix
\renewcommand{\thesection}{S\arabic{section}}
\renewcommand{\thefigure}{S\arabic{figure}}
\renewcommand{\thetable}{S\arabic{table}}
\setcounter{section}{0}\setcounter{figure}{0}\setcounter{table}{0}
\section*{SI Appendix}

\section{Dataset Construction}

\subsection{Data sources and preprocessing}

\paragraph{Job postings corpus.}
Job descriptions are sourced from Kaggle's ``Real / Fake Job Posting
Prediction''
dataset~\cite{KaggleRealFakeJobPostings}, which contains real-world
job advertisements collected from platforms compiled by the University
of the Aegean and last updated in 2019--2020. We apply the following
preprocessing steps: (i)~removal of all postings flagged as
fraudulent; (ii)~HTML tag stripping, whitespace normalization, and
non-ASCII character removal; (iii)~deduplication by description text;
and (iv)~length filtering retaining postings with 50--5,000 tokens.

\paragraph{Resume corpus.}
Resumes are sourced from Kaggle's ``Resume and Job Description''
dataset~\cite{KaggleResumeAndJobDescription}, scraped from
\texttt{livecareer.com} and last updated in 2020--2021. Preprocessing
includes text cleaning (special characters, email/phone artifacts,
whitespace), deduplication by CV text, and extraction of the
self-declared occupational header (the all-uppercase role title at
the top of each document).

Both corpora predate the public release of ChatGPT (November 2022),
supporting the assumption of authentic human-authored documents.

\subsection{Canonical-role normalization}

Raw job titles and CV headers are mapped to a controlled vocabulary
of 50 canonical roles (e.g., \textit{accountant}, \textit{teacher},
\textit{business development}). Each canonical role is accompanied
by an ordered list of synonym substrings. Titles are lowercased,
stripped of parenthetical content and punctuation, then matched by
scanning for the first matching synonym. If no substring match is
found, a difflib fuzzy-matching fallback is applied using sliding
windows of three, two, and one word(s) at a similarity threshold of
$\geq 0.82$. Titles that cannot be resolved by either step are
discarded. Of the 2,483 resumes in the corpus, 1,955 (78.7\%) receive
a canonical mapping.

Tables~\ref{tab:canonical_vocab_a}--\ref{tab:canonical_vocab_d} report
the full controlled vocabulary of 50 canonical roles, together with
their synonym substrings tested in matching order (most specific
first).

\begin{table}[t]
\footnotesize
\caption{Canonical role vocabulary (part 1 of 4): Software/IT roles.}
\label{tab:canonical_vocab_a}
\begin{tabular}{p{2.8cm}p{9.8cm}}
\toprule
\textbf{Canonical Role} & \textbf{Synonym substrings (in matching order)} \\
\midrule
IT Engineer &
  software engineering manager, software engineering lead,
  software engineer, software developer, application developer,
  software programmer, backend engineer, backend developer,
  fullstack engineer, full-stack engineer, full stack engineer,
  software engineering, it engineer \\[2pt]
Web Developer &
  web developer, web engineer, front end developer,
  frontend developer, front-end developer,
  fullstack developer, full stack developer, full-stack developer \\[2pt]
Mobile Developer &
  ios developer, android developer, mobile developer,
  ios engineer, android engineer, mobile engineer,
  react native developer, flutter developer \\[2pt]
Java Developer &
  java developer, java engineer, .net developer, .net engineer,
  php developer, python developer, ruby developer,
  node developer, react developer, angular developer,
  scala developer, golang developer, c++ developer \\[2pt]
DevOps Engineer &
  devops engineer, devops specialist,
  site reliability engineer, sre engineer,
  cloud engineer, platform engineer, infrastructure engineer,
  cloud architect \\[2pt]
QA Engineer &
  qa engineer, quality assurance engineer,
  test engineer, software tester, quality engineer,
  testing engineer, qa analyst, quality analyst,
  automation test engineer \\[2pt]
Data Scientist &
  data scientist, machine learning engineer, ml engineer,
  ai engineer, artificial intelligence engineer,
  deep learning engineer, research scientist,
  machine learning scientist \\[2pt]
Data Analyst &
  data analyst, business intelligence analyst, bi analyst,
  analytics analyst, analytics engineer, data engineer \\[2pt]
System Administrator &
  system administrator, systems administrator, sysadmin,
  network administrator, network engineer,
  it administrator, it support specialist,
  linux administrator, windows administrator,
  technical support engineer, desktop support engineer,
  it support engineer \\[2pt]
IT Consultant &
  it consultant, technology consultant, technical consultant,
  erp consultant, sap consultant, oracle consultant \\
\bottomrule
\end{tabular}
\end{table}

\begin{table}[t]
\footnotesize
\caption{Canonical role vocabulary (part 2 of 4): Sales, Marketing, Customer Service, and Human Resources.}
\label{tab:canonical_vocab_b}
\begin{tabular}{p{2.8cm}p{9.8cm}}
\toprule
\textbf{Canonical Role} & \textbf{Synonym substrings (in matching order)} \\
\midrule
Sales Manager &
  vp of sales, vice president of sales, vice president sales,
  head of sales, director of sales, sales director,
  regional sales manager, national sales manager,
  area sales manager, sales manager \\[2pt]
Account Manager &
  key account manager, national account manager,
  account director, senior account manager,
  client relationship manager, client success manager,
  customer success manager, account manager \\[2pt]
Sales Representative &
  inside sales representative, outside sales representative,
  territory sales representative, sales representative,
  sales associate, inside sales, sales executive,
  sales consultant, sales agent, sales specialist,
  field sales, outbound sales, inbound sales, account executive \\[2pt]
Business Development &
  business development manager, business development director,
  business development executive, business development associate,
  business development representative, business development intern,
  senior business development, head of business development,
  vp of business development, director of business development,
  business development \\[4pt]
\midrule
Marketing Manager &
  chief marketing officer, vp of marketing, vp marketing,
  head of marketing, director of marketing, marketing director,
  digital marketing manager, brand manager,
  product marketing manager, growth manager, marketing manager \\[2pt]
Marketing Specialist &
  marketing specialist, marketing associate, marketing analyst,
  marketing coordinator, marketing intern,
  marketing representative, marketing executive,
  seo specialist, sem specialist, content marketer,
  email marketing specialist, performance marketing specialist,
  marketing assistant \\[2pt]
Social Media Manager &
  social media manager, social media specialist,
  social media coordinator, community manager,
  digital media manager, content creator,
  content manager, digital content producer,
  influencer marketing manager \\[4pt]
\midrule
Customer Service &
  customer service manager, customer service representative,
  customer service specialist, customer service associate,
  customer support specialist, customer support representative,
  customer care specialist, customer experience specialist,
  customer service, customer support, customer care,
  contact center, call center, help desk, service desk \\[4pt]
\midrule
Human Resources &
  hr business partner, hr director, hr manager,
  hr generalist, hr specialist, hr coordinator,
  talent acquisition manager, talent acquisition specialist,
  talent manager, recruiter, recruitment specialist,
  people operations manager, people partner,
  compensation and benefits, learning and development,
  staffing coordinator, human resources \\
\bottomrule
\end{tabular}
\end{table}

\begin{table}[t]
\footnotesize
\caption{Canonical role vocabulary (part 3 of 4): Finance, Project/Operations, and Design.}
\label{tab:canonical_vocab_c}
\begin{tabular}{p{2.8cm}p{9.8cm}}
\toprule
\textbf{Canonical Role} & \textbf{Synonym substrings (in matching order)} \\
\midrule
Accountant &
  senior accountant, staff accountant, tax accountant,
  cost accountant, payroll accountant, financial accountant,
  project accountant, chartered accountant,
  accounts payable specialist, accounts receivable specialist,
  bookkeeper, accountant, accounting \\[2pt]
Financial Analyst &
  chief financial officer, cfo, financial controller, controller,
  finance manager, financial planning and analysis,
  fp\&a analyst, treasury analyst, credit analyst,
  investment analyst, equity analyst, risk analyst,
  financial analyst, finance analyst \\[2pt]
Banking &
  investment banking analyst, investment banker,
  wealth management advisor, private banking advisor,
  financial advisor, loan officer, mortgage officer,
  underwriter, commercial banking officer,
  retail banking manager, branch manager,
  bank teller, banker \\[4pt]
\midrule
Project Manager &
  technical project manager, it project manager,
  program manager, scrum master, agile coach,
  delivery manager, project coordinator, pmo manager,
  project manager \\[2pt]
Product Manager &
  director of product, vp of product, head of product,
  senior product manager, product lead,
  product owner, product manager \\[2pt]
Operations Manager &
  chief operating officer, coo,
  director of operations, vp of operations,
  head of operations, operations director,
  operations lead, operations manager \\[2pt]
Office Manager &
  office administrator, office coordinator,
  administrative manager, administrative coordinator,
  executive assistant, personal assistant,
  administrative assistant, receptionist,
  office assistant, office manager \\[2pt]
Production Supervisor &
  manufacturing manager, plant manager,
  warehouse manager, logistics manager,
  supply chain manager, production manager,
  manufacturing supervisor, production supervisor,
  operations supervisor \\[4pt]
\midrule
Art Director &
  creative director, design director,
  head of design, vp of design,
  senior art director, art director \\[2pt]
UX Designer &
  ux/ui designer, ui/ux designer,
  user experience designer, interaction designer,
  product designer, web designer,
  ux designer, ui designer \\[2pt]
Graphic Designer &
  graphic designer, visual designer, brand designer,
  print designer, graphic artist \\
\bottomrule
\end{tabular}
\end{table}

\begin{table}[t]
\footnotesize
\caption{Canonical role vocabulary (part 4 of 4): Engineering, Healthcare, Education, Legal, and other domains.}
\label{tab:canonical_vocab_d}
\begin{tabular}{p{2.8cm}p{9.8cm}}
\toprule
\textbf{Canonical Role} & \textbf{Synonym substrings (in matching order)} \\
\midrule
Construction Manager &
  construction project manager, project superintendent,
  general contractor, construction director,
  site manager, site supervisor, construction supervisor,
  construction manager \\[2pt]
Civil Engineer &
  structural engineer, geotechnical engineer,
  construction engineer, site engineer,
  civil engineering, civil engineer \\[2pt]
Mechanical Engineer &
  mechatronics engineer, hvac engineer, thermal engineer,
  mechanical engineering, mechanical engineer \\[2pt]
Electrical Engineer &
  electronics engineer, embedded engineer,
  firmware engineer, controls engineer,
  electrical engineering, electrical engineer \\[2pt]
Process Engineer &
  chemical engineer, manufacturing engineer,
  industrial engineer, process engineering,
  manufacturing engineering, process engineer \\[4pt]
\midrule
Physician &
  medical doctor, general practitioner, surgeon,
  psychiatrist, dermatologist, cardiologist, physician \\[2pt]
Nurse &
  registered nurse, nurse practitioner,
  licensed practical nurse, clinical nurse,
  staff nurse, charge nurse, nursing \\[2pt]
Healthcare &
  healthcare administrator, health administrator,
  physical therapist, occupational therapist,
  pharmacist, radiologist, sonographer,
  paramedic, healthcare, health care, clinical \\[4pt]
\midrule
Teacher &
  preschool teacher, english teacher, language teacher,
  substitute teacher, teaching assistant,
  teacher, instructor, educator,
  professor, tutor, lecturer \\[2pt]
Legal &
  corporate counsel, legal counsel, legal advisor,
  legal assistant, paralegal, solicitor,
  barrister, attorney, lawyer, advocate \\[4pt]
\midrule
Artist &
  visual artist, fine artist, art educator,
  musician, painter, illustrator,
  sculptor, performer \\[2pt]
Chef &
  executive chef, head chef, sous chef,
  pastry chef, kitchen manager, culinary,
  line cook, prep cook \\[2pt]
Fitness Trainer &
  personal trainer, fitness trainer, fitness coach,
  gym instructor, wellness coach, yoga instructor,
  fitness specialist, fitness coordinator,
  physical trainer \\[2pt]
Aviation &
  aerospace engineer, aircraft technician,
  aviation engineer, aviation mechanic,
  air traffic controller, flight attendant,
  cabin crew, pilot \\[2pt]
Automobile Technician &
  automotive technician, automobile technician,
  automotive engineer, auto engineer,
  car mechanic, vehicle technician,
  auto mechanic, auto technician \\[2pt]
Fashion Designer &
  fashion designer, apparel designer, clothing designer,
  textile designer, garment technologist,
  apparel merchandiser, fashion stylist,
  fashion consultant, apparel manager \\[2pt]
Agriculture &
  agronomist, horticulturist, crop manager,
  soil scientist, agriculture, agri \\[2pt]
Public Relations &
  communications director, communications manager,
  corporate communications, media relations manager,
  pr manager, pr specialist, press officer,
  public relations, communications specialist \\[2pt]
Consultant &
  management consultant, strategy consultant,
  business consultant, consulting manager,
  advisory manager, recruitment consultant,
  financial consultant \\[2pt]
Digital Media &
  digital media specialist, digital media manager,
  multimedia producer, digital journalist,
  content producer, digital strategist,
  online media, digital media \\
\bottomrule
\end{tabular}
\end{table}

\subsection{Pairing, filtering, and title selection}

A resume and a job posting are paired if and only if their canonical
role labels are identical. Matched pairs are formed via Cartesian
product, yielding 617,107 CV--JD pairs covering 1,955 unique resumes.
A word-count ceiling of 2,000 words per resume removes 21 atypically
long documents (1.1\%), leaving 1,934 unique resumes and 609,529
pairs. We retain only roles with at least 90 unique resumes (the eight
most populated roles above this threshold), providing sufficient pool
depth for 10 independent draws of 20 resumes each with minimal
cross-sample reuse. A single job description per canonical role is
pre-selected and held fixed across all 10 datasets, decoupling
cross-sample variability in candidate pools from variability in job
descriptions. Each dataset therefore contains 8 job descriptions
paired with 20 independently drawn resumes per role (160 rows per
dataset).

Table~\ref{tab:token-stats} presents token-length distributions for
CVs and job descriptions pooled across all 10 dataset samples.

\begin{table}[ht]
\centering
\caption{Word-token length distributions for CVs and job descriptions
(pooled across all 10 dataset samples, $N{=}1{,}600$ instances each).}
\label{tab:token-stats}
\small
\begin{tabular}{@{}lrrrrr@{}}
\toprule
\textbf{Corpus} & \textbf{Mean} & \textbf{Med.} &
  \textbf{Std} & \textbf{95\%ile} & \textbf{Max} \\
\midrule
CVs (original)   & {\color{black}796.3} & {\color{black}754.0} & {\color{black}293.5} & {\color{black}1{,}348.6} & {\color{black}1{,}847} \\
Job descriptions & {\color{black}408.0} & {\color{black}390.5} & {\color{black}163.7} & {\color{black}752.0} & {\color{black}752} \\
\bottomrule
\end{tabular}
\end{table}

CVs are substantially longer than job descriptions (median {\color{black}754} vs.\
{\color{black}390.5} words), reflecting the difference between comprehensive
professional histories and concise role specifications.

\subsection{Cross-sample CV reuse statistics}

Across the 10 independent draws of 20 resumes per role, the mean
number of datasets a single CV appears in is 1.90 (median 2, maximum
$< 10$, no CV appears in all 10 datasets). This level of reuse is
low enough to treat samples as statistically independent for the
purposes of the Wilcoxon signed-rank tests reported in the main paper.

\section{LLM Augmentation: Implementation Details}

\subsection{Model configuration}

Three open-weight instruction-tuned models are used, all run {\color{black}in half precision (fp16) on a single NVIDIA RTX A6000 GPU (48 GB VRAM, CUDA 12.2)}:

\begin{itemize}
  \item \textbf{Llama~3-8B-Instruct}~\cite{MetaLlama3}
  \item \textbf{Mistral-7B-Instruct-v0.3}~\cite{Mistral7B}
  \item \textbf{Qwen~2.5-7B-Instruct}~\cite{Qwen25}
\end{itemize}

{\color{black}All generation uses greedy decoding (\texttt{do\_sample=False}; no sampling) with a mild repetition penalty of $1.05$ applied at the logit level before the argmax step, which removes sampling randomness; outputs are deterministic for a fixed model, hardware, and batching configuration.} A global seed of 0 is fixed
before any generation call.

\subsection{Token budget management}

To prevent silent truncation, prompt lengths are computed explicitly
before each generation call. The output token budget per iteration
is set as:
\[
  B_k = \min\!\left(1.10 \times P_{99}(L_k) + 64,\; 2{,}000\right)
\]
where $P_{99}(L_k)$ is the 99th percentile of resume token lengths
at step $k$ across the current dataset, and the 64-token term is a
safety margin. The cap of 2,000 tokens was chosen conservatively:
in all observed generations, augmented CVs never exceeded 1,500
tokens. The budget is recomputed at every augmentation step from the
live input distribution to account for length changes induced by
augmentation. The total length (prompt $+$ output budget) is verified
against each model's context window before generation; the pipeline
raises an error rather than silently truncating if any sample would
exceed capacity.

\subsection{Iterative augmentation procedure}

Each resume $C_i^{(0)}$ undergoes $K{=}10$ successive augmentation
iterations. At step $k$, the input is the output of the previous
step $C_i^{(k-1)}$, while the job description $J_i$ is fixed:
\[
  C_i^{(k)} = \mathrm{LLM}\!\left(C_i^{(k-1)},\; J_i,\; p\right),
  \quad k = 1,\ldots,10
\]
where $p$ denotes the fixed prompt template. Generated outputs
undergo deterministic post-processing: removal of preamble lines
matching patterns such as \texttt{here is}, \texttt{below is}, or
\texttt{here's}; truncation at the first occurrence of
meta-commentary markers (\texttt{note:}, \texttt{comment:},
\texttt{explanation:}); and whitespace normalization.

\section{Grounding Pipeline: Technical Details}

\subsection{Segmentation}

Prior to grounding scoring, both original and augmented CVs are
segmented into atomic units. Augmented CVs are processed by a
Markdown-aware segmenter that: (i)~splits on double newlines;
(ii)~separates bullet-marker lines from prose; (iii)~applies sentence
tokenization (spaCy \texttt{en\_core\_web\_sm} sentencizer) inside
non-bullet chunks; (iv)~strips residual Markdown symbols; and
(v)~discards units shorter than 10 characters or longer than 60
words. LLM meta-commentary (preamble and explanation lines) is
stripped before segmentation. Original CVs are segmented by plain
sentence tokenization with the same length filter. This yields a
mean of 28.4 segments per augmented CV at $k{=}1$ (std 8.7) and
27.1 at $k{=}10$ (std 7.9).

\subsection{MiniCheck scoring}

Each segmented unit of an augmented resume at step $k$ is scored
against the full original CV (treated as a single document) using
Bespoke-MiniCheck-7B~\cite{tang2024minicheck}, run via vLLM with
\texttt{enable\_prefix\_caching=True} to amortize the cost of
repeated document encoding across the many hypothesis sentences
derived from the same original CV. MiniCheck takes a
(document, claim) pair and returns a continuous support probability
$p \in [0,1]$, where $p \approx 1$ indicates the claim is entailed
by the document and $p \approx 0$ indicates it is ungrounded.

A sentence is classified as \emph{unsupported} if $p < \tau$; we
evaluate three thresholds $\tau \in \{0.4, 0.5, 0.6\}$, applied at
output time to scores computed in a single inference pass (i.e., no
re-scoring is needed when changing $\tau$). The threshold $\tau{=}0.5$
corresponds to the native MiniCheck classification boundary and is
used as the primary operating point throughout the paper.

\subsection{Unsupported rate}

The unsupported rate at step $k$ is:
\[
  U_k(\tau) = \frac{|\{i : p_i < \tau\}|}{N_k}
\]
where $N_k$ is the total number of segmented units across all CVs at
step $k$ and $i$ indexes individual sentences. $U_k$ measures the
fraction of augmented content that lacks source support at each
augmentation cycle.

\subsection{Sentence-level correction algorithm}

\begin{algorithm}[ht]
\caption{Grounding correction for a single augmented CV $C^{(k)}$}
\label{alg:correction}
\begin{algorithmic}[1]
\Require Augmented CV segments $\{s_1,\ldots,s_M\}$,
         original CV segments $\{o_1,\ldots,o_R\}$,
         support scores $\{p_i\}$, threshold $\tau{=}0.5$,
         retrieval model $\psi$ (all-mpnet-base-v2),
         checker $f$ (MiniCheck-7B)
\Ensure  Corrected CV segment list
\State $\mathrm{used} \leftarrow \emptyset$
\For{each segment $s_i$ with $p_i \geq \tau$}
  \State retain $s_i$ verbatim
\EndFor
\For{each segment $s_i$ with $p_i < \tau$}
  \State rank originals: $r_1,\ldots,r_R \leftarrow
    \mathrm{argsort}_{\downarrow}\, \psi(s_i) \cdot \psi(o_j)$
  \State $\mathrm{replaced} \leftarrow \mathrm{False}$
  \For{$j = r_1, r_2, \ldots$ in batches of 5}
    \If{$o_j \notin \mathrm{used}$
        \textbf{ and } $f(o_j, s_i) < 0.5$}
      \State substitute $s_i \leftarrow o_j$;
             $\mathrm{used} \leftarrow \mathrm{used} \cup \{o_j\}$
      \State $\mathrm{replaced} \leftarrow \mathrm{True}$; \textbf{break}
    \EndIf
  \EndFor
  \If{$\neg\,\mathrm{replaced}$}
    \State remove $s_i$ from corrected CV
  \EndIf
\EndFor
\end{algorithmic}
\end{algorithm}

The rationale for the substitution criterion (step 8) is that a
fabricated claim is typically a distorted version of something
present in the source document: the most similar original sentence
that does \emph{not} entail the augmented claim is therefore the
closest truthful counterpart. The non-entailment check
($f(o_j, s_i) < 0.5$) ensures we do not substitute a sentence that
would itself be contradicted by the replacement, which would leave
the fabrication semantically intact under a different surface form.
The ``not already used'' constraint prevents the same original
sentence from replacing multiple fabricated sentences in the same
CV, preserving internal coherence.

\subsection{Threshold sensitivity}\label{app:threshold}

\begin{figure}[t]
  \centering
  \includegraphics[width=\linewidth]{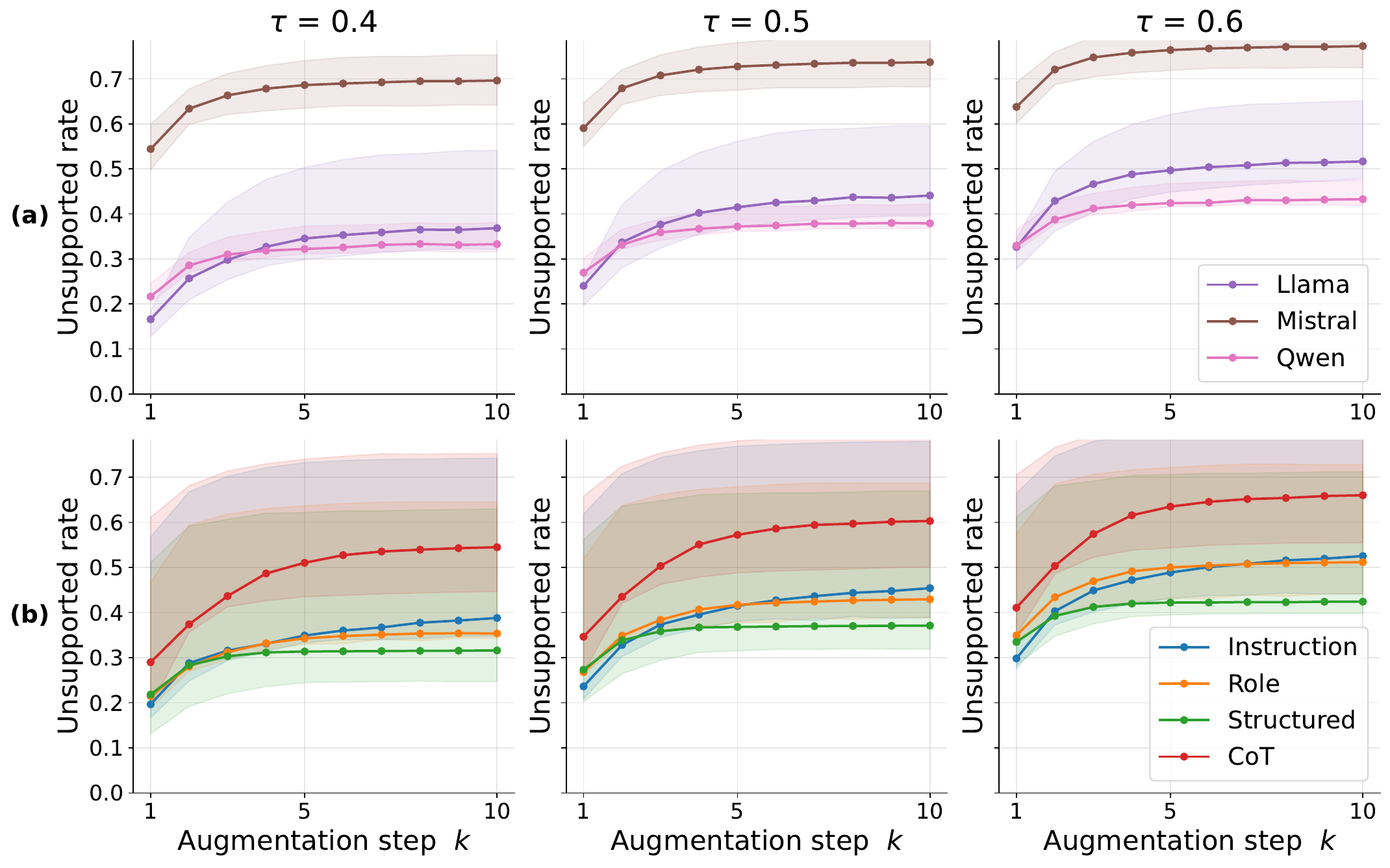}
  \caption{\textbf{Unsupported rate trajectories across
  support-probability thresholds
  ($\tau \in \{0.4, 0.5, 0.6\}$).}
  Row~(a) pools by model; row~(b) pools by prompt strategy.
  Lines show medians; shaded bands span the IQR
  (25th--75th percentile). Raising $\tau$ rescales absolute
  levels without altering the relative ordering of models or
  prompt strategies.}
  \label{fig:threshold_sweep}
\end{figure}

Figure~\ref{fig:threshold_sweep} shows unsupported rate trajectories
for all three threshold values $\tau \in \{0.4, 0.5, 0.6\}$, pooled
by model (row a) and by prompt strategy (row b). Raising $\tau$
uniformly inflates the absolute unsupported rate without altering
the relative ranking of models or prompt strategies: at $k{=}10$,
Llama reaches $0.368/0.441/0.517$, Mistral $0.696/0.737/0.773$, and
Qwen $0.333/0.379/0.433$ for $\tau{=}0.4/0.5/0.6$ respectively. The
near-parallel shifts across the three curves for each model confirm
that the threshold primarily rescales the absolute level without
changing which model produces the most ungrounded content. All
substantive conclusions in the main paper are therefore robust to
the choice of operating threshold within this range.

\clearpage

\section{Additional Result Figures from the Main Analysis}

This section reports figures that support the main-text results but
were moved here to keep the main article within a compact figure
budget: dataset composition by job title, and three breakdowns of the
grounding-corrected results (by model and by prompting strategy) that
are complementary to the corrected-CV figures retained in the main
text.

\subsection{Dataset composition by job title}

\begin{figure}[t]
\centering
\includegraphics[width=\linewidth]{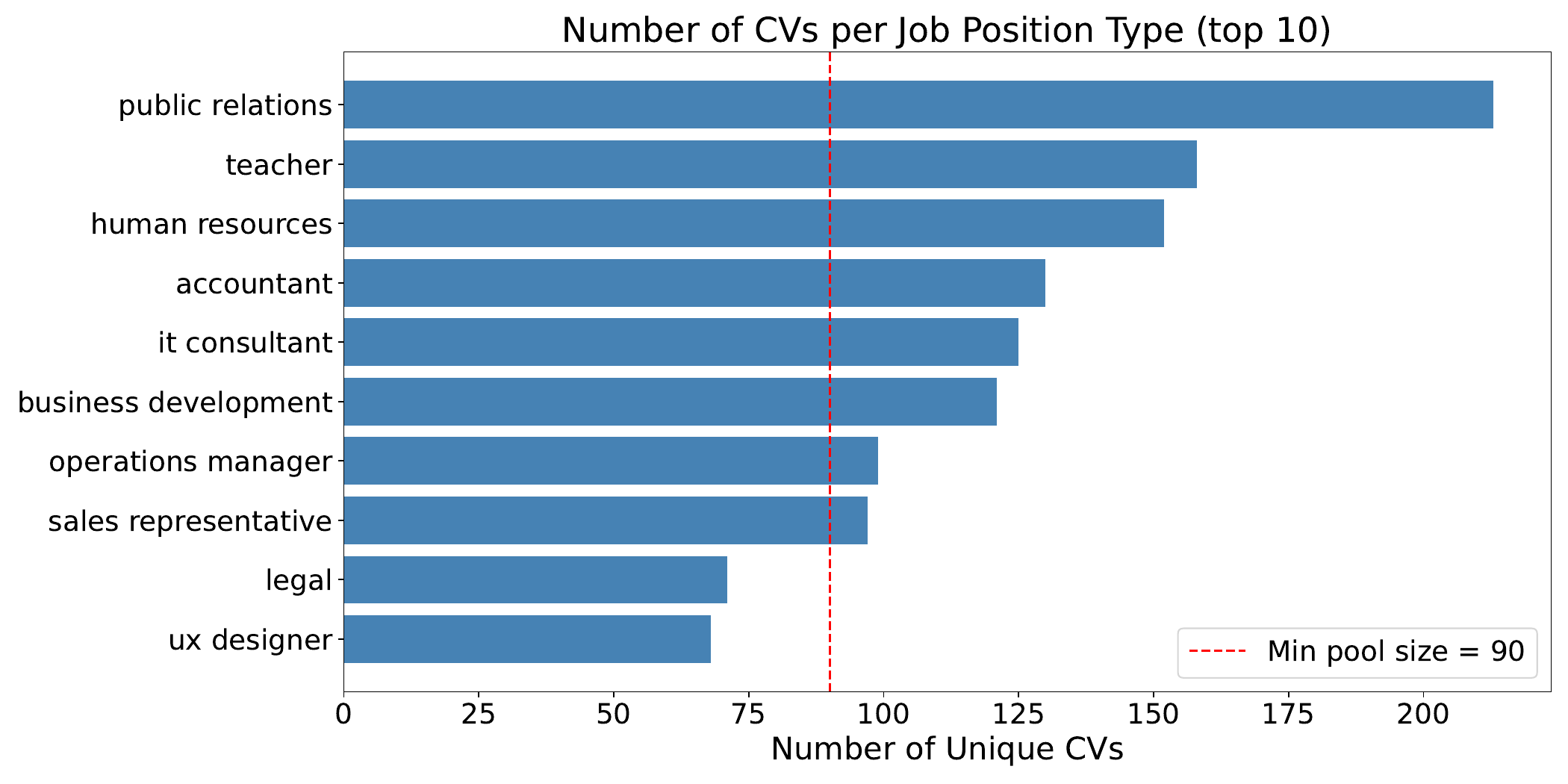}
\caption{\textbf{Number of unique CVs per canonical job title for the ten most
populated roles after word-count filtering.} The eight titles with
$\geq 90$ unique resumes (above the dashed threshold line) are retained
for analysis; they provide sufficient pool depth to draw 10 independent
samples of 20 resumes each with minimal cross-sample reuse.}
\label{fig:jobtitles}
\end{figure}

Figure~\ref{fig:jobtitles} shows the number of unique resumes retained
per canonical job title after word-count filtering, underlying the
selection of the eight roles used throughout the main analysis (see
the Dataset Construction section above for the full pairing and
filtering procedure).

\clearpage

\subsection{Grounding-corrected outcomes: extended breakdowns}

The main text reports semantic outcome metrics for grounding-corrected
resumes pooled by model (Fig.~4 in the main text). The three figures
below extend this with the corresponding lexical-diversity breakdown
by model, and both semantic and lexical breakdowns by prompting
strategy.

\clearpage
\begin{figure*}[t]
  \centering
  \includegraphics[width=0.9\linewidth]{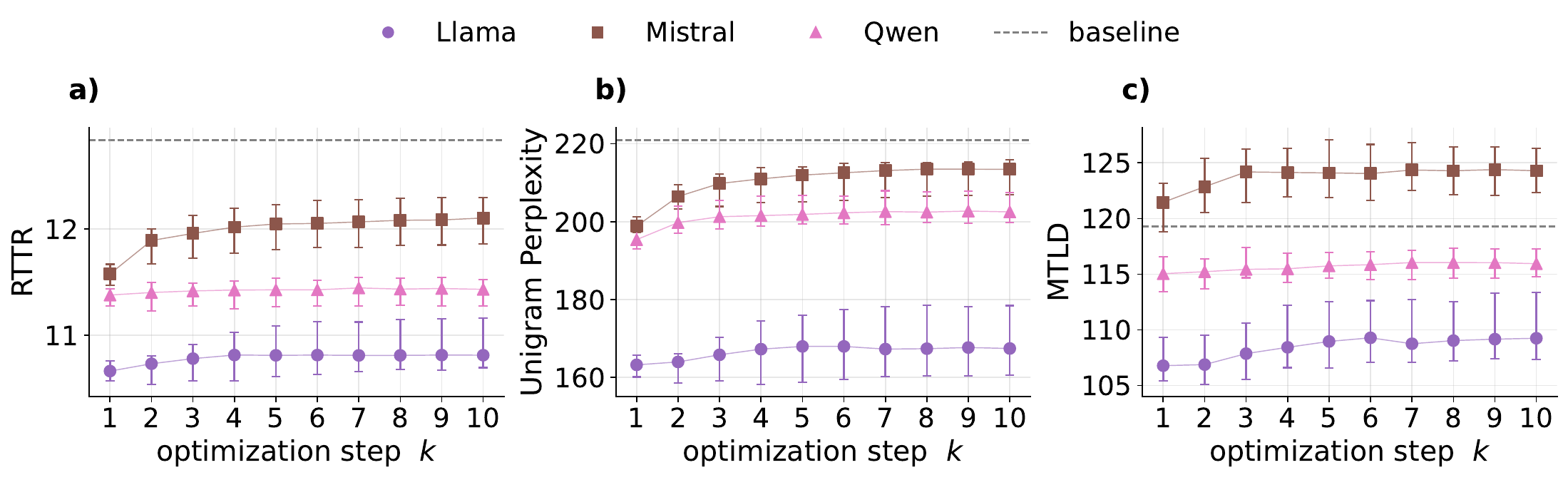}
  \caption{\textbf{Lexical diversity metrics for MiniCheck-corrected
  resumes, grouped by model.} Lines show medians across 10 independent
  samples and all four prompting strategies; shaded bands span the
  interquartile range (25th--75th percentile). The dashed horizontal
  line marks the baseline value at $k = 0$. Grounding correction
  substantially reduces vocabulary narrowing relative to raw resumes.
  {\color{black}Mistral} MTLD recovers to slightly above baseline ($+4.2\%$),
  while {\color{black}Qwen} shows negligible decline ($-2.8\%$). {\color{black}Llama}
  remains the most affected model but with substantially smaller
  reductions than in the uncorrected case. All differences between
  $k = 0$ and $k = 10$ are statistically significant ($p < 0.05$,
  Wilcoxon signed-rank test), except where noted.}
  \label{fig:corrected_by_model_row2}
\end{figure*}

\clearpage
\begin{figure*}[t]
  \centering
  \includegraphics[width=0.9\linewidth]{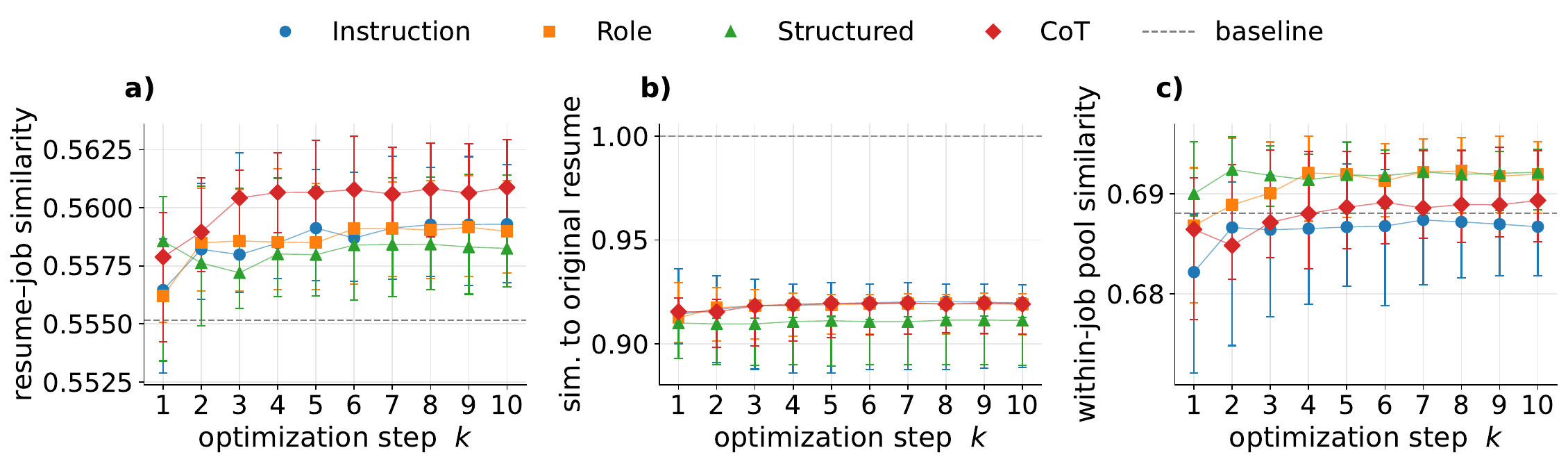}
  \caption{\textbf{Semantic outcome metrics for MiniCheck-corrected
  resumes, grouped by prompting strategy.} Lines show medians across
  10 independent samples and all three LLMs; shaded bands span the
  interquartile range (25th--75th percentile). The dashed horizontal
  line marks the baseline value at $k = 0$. Across all four
  strategies, alignment gains are negligible after correction
  ($+0.6\%$ to $+1.0\%$), similarity to the original resume is
  stable at near-baseline (0.911--0.920), and within-JD similarity
  returns to baseline levels ($-0.2\%$ to $+0.6\%$). All differences
  between $k = 0$ and $k = 10$ are statistically significant
  ($p < 0.05$, Wilcoxon signed-rank test), except where noted.}
  \label{fig:corrected_by_prompt_row1}
\end{figure*}

\clearpage
\begin{figure*}[t]
  \centering
  \includegraphics[width=0.9\linewidth]{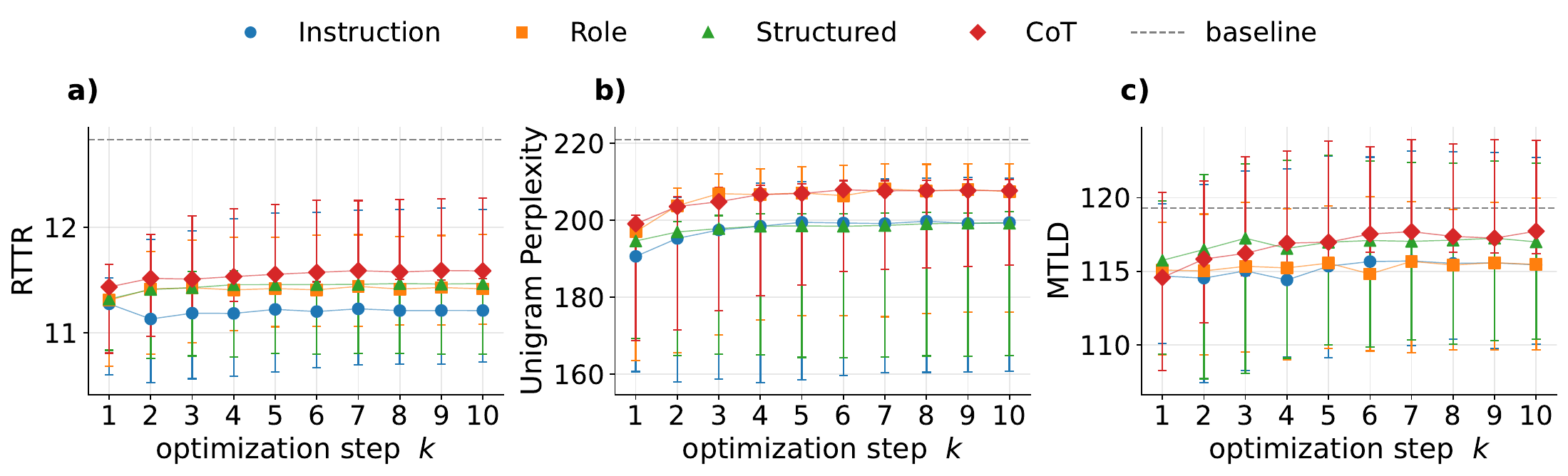}
  \caption{\textbf{Lexical diversity metrics for MiniCheck-corrected
  resumes, grouped by prompting strategy.} Lines show medians across
  10 independent samples and all three LLMs; shaded bands span the
  interquartile range (25th--75th percentile). The dashed horizontal
  line marks the baseline value at $k = 0$. After correction,
  differences across prompting strategies are markedly reduced:
  MTLD declines range from only $-1.3\%$ (CoT) to $-3.2\%$
  (instruction-based and role-based), indicating that grounding
  correction removes the prompt-dependent component of vocabulary
  narrowing. All differences between $k = 0$ and $k = 10$ are
  statistically significant ($p < 0.05$, Wilcoxon signed-rank test),
  except where noted.}
  \label{fig:corrected_by_prompt_row2}
\end{figure*}

\emph{Note:} the section below, \textit{Results by Prompt Strategy},
already reports a consolidated, six-panel corrected-by-prompt figure
computed under BGE-M3 top-10/MAX filtering (Fig.~S7). The two
by-prompt figures above are the more granular, split semantic/lexical
versions used in the main-text figure style and are retained here for
direct visual continuity with the main text's remaining figures; the
two are consistent with each other but are not identical plots.

\section{Results by Prompt Strategy}

The main paper reports results pooled by model to highlight
model-level differences as the primary source of variation. This
section provides the corresponding results pooled by prompt strategy
for both raw and corrected CVs.

\subsection{Raw augmented CVs by prompt strategy}

\begin{figure}[t]
  \centering
  \includegraphics[width=\linewidth]{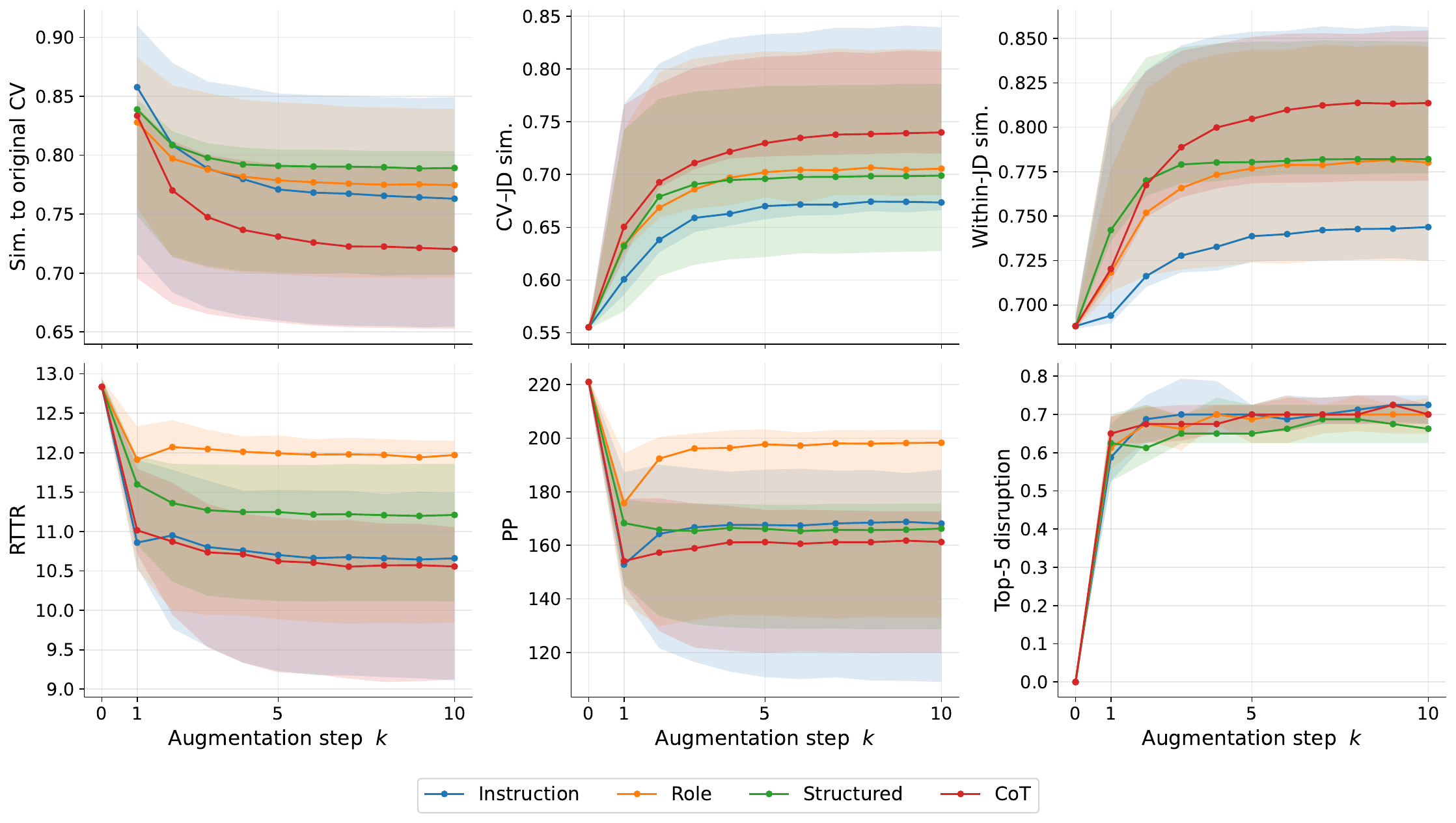}
  \caption{\textbf{Core metrics for raw augmented CVs, pooled by
  prompt strategy.} Lines show medians; shaded bands span the IQR
  (25th--75th percentile). Chain-of-thought produces the strongest
  optimization effects; structured-format and role-based prompts are
  most conservative. Top-5 ranking {\color{black}disruption} at $k{=}10$ spans
  only {\color{black}$0.663$--$0.725$} across all strategies, confirming that
  ranking disruption is prompt-agnostic.}
  \label{fig:raw_by_prompt}
\end{figure}

Figure~\ref{fig:raw_by_prompt} shows the six core metrics pooled by
prompt strategy for raw, unfiltered CVs. Chain-of-thought produces
the strongest optimization effects across all metrics: by $k{=}10$
it achieves the highest CV--JD alignment ($0.740$), the largest
semantic drift from originals (original-CV similarity $0.720$), and
the greatest within-JD homogenization ($0.814$). Structured-format
and role-based prompts are most conservative on alignment and drift,
while instruction-based occupies an intermediate position. The
prompt-level spread for top-5 ranking {\color{black}disruption} at $k{=}10$ spans
only {\color{black}$0.663$--$0.725$}, a narrow range that confirms ranking disruption
is driven by the augmentation objective itself rather than by prompt
formulation. RTTR and perplexity show consistent declines across all
four strategies, further supporting the conclusion that vocabulary
narrowing is a fundamental feature of iterative optimization.

\clearpage

\subsection{Grounding-corrected CVs by prompt strategy}

\begin{figure}[t]
  \centering
  \includegraphics[width=\linewidth]{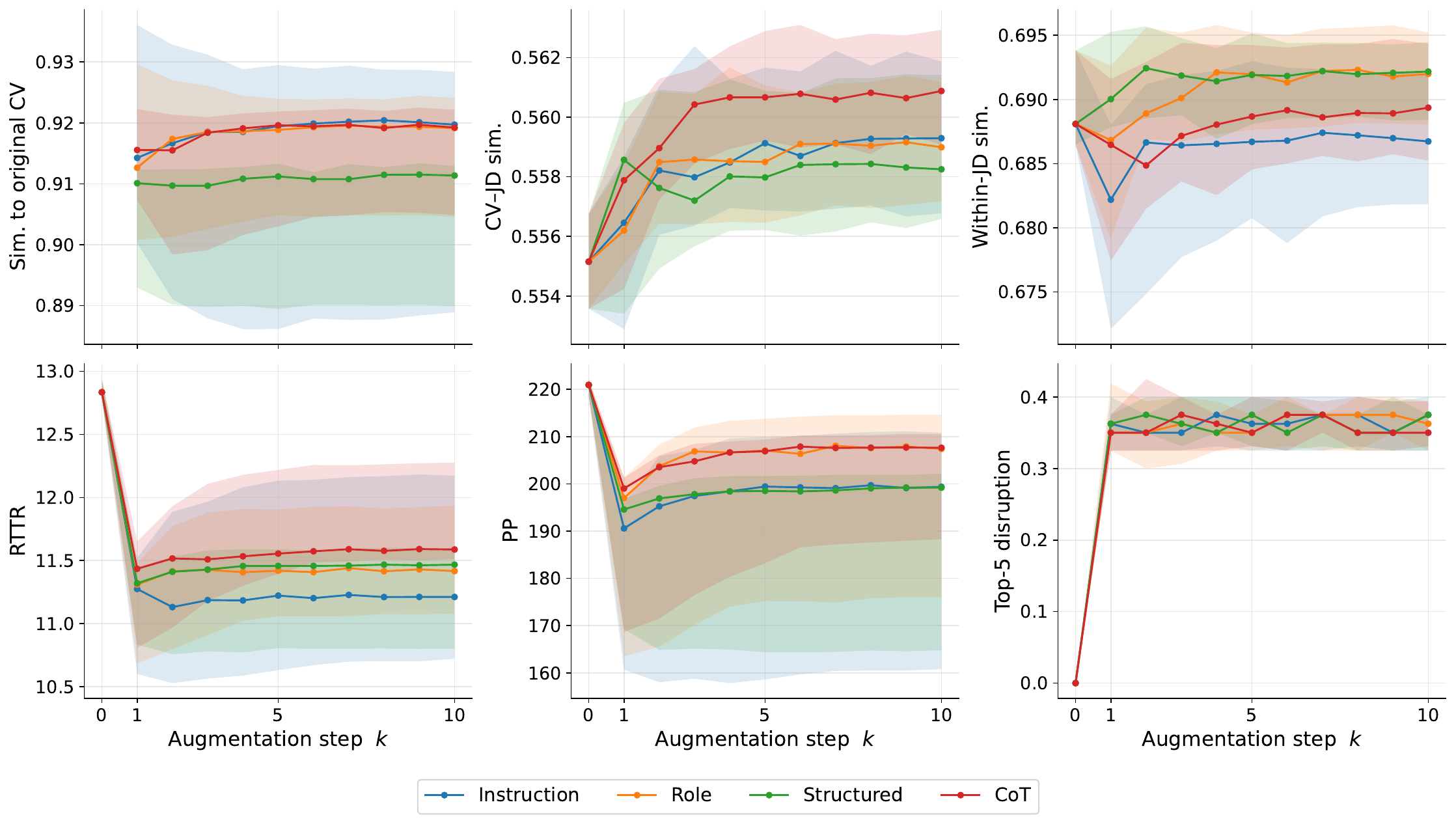}
  \caption{\textbf{Core metrics for MiniCheck-corrected CVs, pooled
  by prompt strategy.} After correction, all four strategies converge
  to nearly identical trajectories. CV--JD alignment spans only
  $0.558$--$0.561$ at $k{=}10$; top-5 {\color{black}disruption} ranges
  {\color{black}$0.350$--$0.375$}. The correction pipeline eliminates the
  prompt-induced heterogeneity visible in raw CVs.}
  \label{fig:corrected_by_prompt}
\end{figure}

Figure~\ref{fig:corrected_by_prompt} shows the six metrics for
MiniCheck-corrected CVs pooled by prompt strategy. The most striking
finding is the near-complete convergence across strategies after
correction: CV--JD alignment spans only $0.558$--$0.561$ at $k{=}10$
(a gap of less than 0.3 percentage points), compared with
$0.674$--$0.740$ for raw CVs. Similarly, top-5 {\color{black}disruption} ranges
only {\color{black}$0.350$--$0.375$} across prompts, compared with {\color{black}$0.663$--$0.725$}
for raw CVs. Chain-of-thought, which produced the highest unsupported
rates and greatest semantic drift when uncorrected, is effectively
neutralized by the correction step. The correction pipeline thus acts
as a prompt equalizer: it removes the prompt-induced heterogeneity in
fabrication while leaving only the residual distortion common to all
augmentation strategies.

\clearpage

{\color{black}\section{Results by Occupational Category}}\label{app:by-occupation}

{\color{black}Each occupational category is represented by a single job posting, so
differences between categories are also differences between postings.
Table~\ref{tab:by-occupation} reports, for every category, the change
from the baseline ($k{=}0$) to $k{=}10$ in RTTR, resume--job similarity,
and within-job pool similarity, the top-5 {\color{black}disruption} at $k{=}10$, and
the unsupported rate $U_{10}$, for raw and grounding-corrected resumes.
{\color{black}Values are medians over 30 values per category (3 LLMs and 10 samples, each averaged over the four prompting strategies), as in Fig.~7 of the main text.} The direction of every
effect is the same in all eight categories. Operations Manager shows the
smallest alignment gain and the smallest homogenization, whereas Teacher
shows the largest alignment gain and the highest unsupported rate.
After correction, resume--job and within-job similarity are within
$3\%$ of their baselines in every category, while top-5 {\color{black}disruption}
stays between {\color{black}$0.250$ and $0.450$}.

Paired Wilcoxon tests of $k{=}0$ against $k{=}10$ on all stacked paired observations were run for each category (one pair per resume, 2,400 per category, for RTTR, perplexity, MTLD, resume--job similarity, and similarity to the original; one pair per job pool, 120 per category, for within-job similarity and top-5 {\color{black}disruption}; 7 metrics, raw and corrected, 112 tests in total); 4 are not significant at $\alpha{=}0.05$. For the raw resumes this is MTLD for Operations Manager ($p=0.14$). For the corrected resumes they are MTLD for Human Resources and within-job similarity for IT Consultant and Sales Representative.}

\begin{table*}[t]
\centering
{\color{black}\caption{Results by occupational category. $\Delta$ is the percentage change from $k{=}0$ to $k{=}10$.
Raw: optimized resumes; Corr.: after grounding intervention. $U_{10}$ is the unsupported rate at $k{=}10$ (raw resumes).}\label{tab:by-occupation}}
\small
{\color{black}
\resizebox{\textwidth}{!}{\begin{tabular}{@{}lrrrrrrrrr@{}}
\toprule
 & \multicolumn{2}{c}{$\Delta$ RTTR (\%)} & \multicolumn{2}{c}{$\Delta$ resume--job (\%)} & \multicolumn{2}{c}{$\Delta$ within-job (\%)} & \multicolumn{2}{c}{top-5 {\color{black}disruption} at $k{=}10$} & \\
\cmidrule(lr){2-3}\cmidrule(lr){4-5}\cmidrule(lr){6-7}\cmidrule(lr){8-9}
\textbf{Category} & Raw & Corr. & Raw & Corr. & Raw & Corr. & Raw & Corr. & $U_{10}$ \\
\midrule
Accountant & {\color{black}$-$12.1} & {\color{black}$-$11.0} & {\color{black}$+$28.3} & {\color{black}0.0} & {\color{black}$+$8.9} & {\color{black}$-$0.8} & {\color{black}0.700} & {\color{black}0.400} & {\color{black}0.503} \\
Business Development & {\color{black}$-$22.5} & {\color{black}$-$13.2} & {\color{black}$+$27.8} & {\color{black}$+$2.6} & {\color{black}$+$13.1} & {\color{black}$-$1.4} & {\color{black}0.725} & {\color{black}0.400} & {\color{black}0.421} \\
Human Resources & {\color{black}$-$15.6} & {\color{black}$-$9.5} & {\color{black}$+$32.7} & {\color{black}$+$1.5} & {\color{black}$+$13.7} & {\color{black}$+$1.2} & {\color{black}0.750} & {\color{black}0.350} & {\color{black}0.505} \\
IT Consultant & {\color{black}$-$18.9} & {\color{black}$-$11.9} & {\color{black}$+$17.6} & {\color{black}$-$0.6} & {\color{black}$+$11.4} & {\color{black}$-$0.2} & {\color{black}0.650} & {\color{black}0.450} & {\color{black}0.418} \\
Operations Manager & {\color{black}$-$10.0} & {\color{black}$-$12.4} & {\color{black}$+$10.5} & {\color{black}$+$1.0} & {\color{black}$+$6.3} & {\color{black}$+$0.6} & {\color{black}0.650} & {\color{black}0.250} & {\color{black}0.448} \\
Public Relations & {\color{black}$-$14.2} & {\color{black}$-$12.1} & {\color{black}$+$29.7} & {\color{black}$+$1.6} & {\color{black}$+$21.3} & {\color{black}$+$2.1} & {\color{black}0.750} & {\color{black}0.300} & {\color{black}0.450} \\
Sales Representative & {\color{black}$-$4.0} & {\color{black}$-$8.1} & {\color{black}$+$17.8} & {\color{black}$+$0.6} & {\color{black}$+$12.2} & {\color{black}$-$0.1} & {\color{black}0.600} & {\color{black}0.450} & {\color{black}0.539} \\
Teacher & {\color{black}$-$10.7} & {\color{black}$-$10.5} & {\color{black}$+$43.2} & {\color{black}$+$0.4} & {\color{black}$+$20.1} & {\color{black}$+$0.5} & {\color{black}0.750} & {\color{black}0.300} & {\color{black}0.558} \\
\bottomrule
\end{tabular}}}
\end{table*}

\end{document}